\documentclass[11pt,a4paper]{article}

\usepackage[utf8]{inputenc}
\usepackage[T1]{fontenc}
\usepackage{lmodern}
\usepackage{textcomp}
\usepackage{amsmath,amssymb}
\usepackage[margin=2cm]{geometry}
\usepackage{setspace}
\usepackage{graphicx}
\setkeys{Gin}{keepaspectratio}   % pandoc emits width and height; never distort a figure
\usepackage{array,calc}
\usepackage{longtable,booktabs}
\usepackage{colortbl}                
\definecolor{tablestripe}{gray}{0.93}
\usepackage{etoolbox}
\usepackage[font=small,labelfont=bf]{caption}
\usepackage[numbers,sort&compress]{natbib}
\usepackage[hidelinks]{hyperref}
\usepackage{xurl}
\usepackage{authblk}
\usepackage{fancyhdr}
\fancypagestyle{firstpage}{%
  \fancyhf{}
  \fancyfoot[L]{\small Preprint submitted to \textit{Space Habitation}}
  \fancyfoot[C]{\small\thepage}
  \fancyfoot[R]{\small\href{mailto:alejandro.martinezcava@upm.es}{alejandro.martinezcava@upm.es}}}
\AtBeginEnvironment{longtable}{\singlespacing\footnotesize}
\providecommand{\tightlist}{\setlength{\itemsep}{0pt}\setlength{\parskip}{0pt}}

\DeclareUnicodeCharacter{00B5}{\textmu{}}
\DeclareUnicodeCharacter{03BC}{\ensuremath{\mu}}
\DeclareUnicodeCharacter{2010}{-}
\DeclareUnicodeCharacter{2070}{\textsuperscript{0}}
\DeclareUnicodeCharacter{2074}{\textsuperscript{4}}
\DeclareUnicodeCharacter{2075}{\textsuperscript{5}}
\DeclareUnicodeCharacter{2076}{\textsuperscript{6}}
\DeclareUnicodeCharacter{207B}{\textsuperscript{$-$}}
\DeclareUnicodeCharacter{2082}{\textsubscript{2}}
\DeclareUnicodeCharacter{2212}{\ensuremath{-}}
\DeclareUnicodeCharacter{2248}{\ensuremath{\approx}}

\title{Wind Engineering in Martian Environments: A Review of Atmospheric Forcing, Low-Density Aerodynamics, Surface Structures and Fluid--Structure Interaction}
\author[1]{Alejandro Martínez-Cava}
\author[1]{Sebastián Franchini}
\date{October 9, 2026}
\affil[1]{Instituto Universitario ``Ignacio Da Riva'' (IDR/UPM),
            Universidad Politécnica de Madrid, Plaza Cardenal Cisneros, 3,
            Madrid, 28040, Spain}

\begin{document}
\maketitle\thispagestyle{firstpage}

\begin{abstract}
A sustained human presence on Mars will place structures in a wind for which terrestrial wind engineering was not calibrated: a CO₂ atmosphere about sixty times less dense than Earth's, in which a 30 m/s wind exerts a dynamic pressure of about 9 Pa, Reynolds numbers fall 35--40-fold and the molecular mean free path reaches the scale of thin edges and films. This review assembles the evidence on which Martian wind engineering can draw, following the chain from the atmosphere to the structure: global and mesoscale circulation, the planetary boundary layer, convective vortices and gusts, and aeolian transport; low-Reynolds-number and rarefied aerodynamics and the facilities and codes available to validate them; rigid and lightweight surface structures; and the fluid--structure interaction of flexible membranes. It then reads the corpus against the links of a design-load chain, from wind statistics to reliability targets, and tabulates what the reviewed studies supply for Mars, supply only for Earth, or leave missing. Three premises are firm: pressurization rather than wind sizes a habitat shell; surface wind is an incompressible problem at Reynolds numbers of 10²--10⁶, with rarefaction confined to thin edges, films, sensing elements and grains; and terrestrial membrane aeroelasticity transfers as mechanism, not as magnitude. Two disconnects remain: atmospheric science does not yet deliver design-basis wind statistics, and no study joins a flexible surface structure, a Martian-density flow and two-way coupling. The review closes by listing the gaps with the measurements or computations that would close them, and by stating the question that the literature cannot settle, whether a thin atmosphere makes a light structure safe or merely different, together with the similarity analysis that answering it requires.
\end{abstract}

\hypertarget{introduction-the-imperative-for-martian-wind-engineering}{%
\section{Introduction: The Imperative for Martian Wind Engineering}\label{introduction-the-imperative-for-martian-wind-engineering}}

\hypertarget{the-next-frontier-sustained-presence-and-surface-infrastructure}{%
\subsection{The Next Frontier: Sustained Presence and Surface Infrastructure}\label{the-next-frontier-sustained-presence-and-surface-infrastructure}}

The wind records behind Martian design speeds cover 350 sols (Viking 1), 1050 sols (Viking 2) and more than 1000 sols (InSight), about 3.5 Martian years pooled across three sites \citep{soureshjani_martian_2023}. Habitat concepts, by contrast, point toward exposure measured in years. Cohen \citep{cohen_first_2015} traced 25 years (1989--2015) of Mars habitat architectures; the 1995 reference assumptions he reports were six crew and 500--600 days on the surface in a conjunction-class mission. He found that the split habitat of the first Mars Design Reference Mission, one module serving as transit habitat, descent vehicle and surface habitat, gave suboptimal modules without the justifying analysis ever being published, and that by 2015 no program had defined the design problem completely and stably; his historical review excludes mass estimates. Stays have since lengthened, from 460 surface days \citep{bell_mars_2005} and a 600-day mission \citep{rossi_computational_2024} to 5--10 years for a cluster of ten habitat units \citep{amini_space-technological_2023}, while Wu et al. \citep{wu_comprehensive_2024} list design life and safety levels among the open problems of extraterrestrial construction.

Design activity has grown accordingly. A bibliometric survey by Cai et al. \citep{cai_earth_2026} counts 530 studies of algorithmic design for extraterrestrial habitats (1981--2025) and 74 Martian habitat R\&D platforms in 19 countries. The same work seeks a geometric prior for deployable Mars habitats in terrestrial buildings: SHAP interaction analysis, random forests and Pareto screening on 630 hospitality buildings in extreme climates, with rehabilitation-phase embodied carbon as a proxy for material turnover, place the largest prefabrication saving in a narrow corridor (Shape Factor 1.01--1.06, Footprint Ratio 0.92--0.94, Aspect Ratio 0.93--0.96). The prior is geometric and carbon-based, so it carries no aerodynamic information, and the authors flag a mechanism mismatch: the wind-driven rain and salt corrosion behind the proxy do not act on Mars, where dust abrasion, particulate CO2 infiltration and thermal-cycling fatigue dominate. Hotels and hospitality buildings also differ from habitats in pressurization and shielding.

For pressurized shells geometry is secondary, because the governing action is internal pressure. Noor et al. \citep{noor_structures_2000} treat inflatable lunar and Martian habitats as pressure vessels, with external pressure below 1\% of the internal value on Mars, and Caiazzo et al. \citep{caiazzo_structures_2026} give 0.6 kPa outside against an optimum of 101 kPa inside. Benaroya et al. \citep{benaroya_engineering_2002} found the same ordering for the Moon (about 103 kPa inside, regolith cover balancing 10--20\% of it at 1.62 m/s²), but the Moon has no atmosphere, so that framework has no wind action and Mars must add one. Soureshjani et al. \citep{soureshjani_sustainable_2023} loaded seven concrete shell forms with self-weight and 1 atm alone. Computed wind pressures support the shortcut for massive shells: 5.42 Pa for 30 m/s at 40 m height \citep{janabadi_structural_2025} and 6.70 Pa for 25.9 m/s \citep{soureshjani_martian_2022}, four orders of magnitude below a pressure difference near 100 kPa.

Permanence, however, adds structures that gas pressure does not stiffen. Amini et al. \citep{amini_space-technological_2023} sized three energy sources per unit, including 3400 m² of photovoltaic cells and a 40 m rotor wind turbine delivering 3105.74 kWh/day in the dust-storm season, when solar output falls and wind rises. The wind neglected for the shell is thus also a resource, but also when treating with energy harvested by light, hardware exposed to wind actions. Solar arrays are prone to develop aeroelastic problems, which become more recurrent as the structures become lighter. Literature on terrestrial context is abundant nowadays. Taylor and Browne \textit{et al.} \citep{taylor2020aeroelastic, browne2020wind}, and Stoyanoff and Cochran \citep{stoyanoff2020wind} gather the physical mechanisms in their recent reviews on the physics and mechanisms that affect photovoltaic structures. Vicente \textit{et al.} analyzed torsional flutter on single-axis solar trackers under turbulent flow conditions \citep{vicente2021torsional}, while Cardenas \textit{et al.} developed a semiempirical study based on experimental testing to predict the onset of the  aeroelastic instabilitie. Ma \textit{et al.} \citep{ma_interference_2026} coupled 2D RANS to a one-degree-of-freedom torsional model of a six-row single-axis solar tracker array at 1:10 scale in turbulent inflow. Shelter effects were investigated, revealing that the three windward rows had the lowest critical speeds and largest amplitudes, and a large front-row amplitude shaded and suppressed instability downstream. The mechanism (leading-edge vortex formation, separation and reattachment) may persist on Mars, but speeds and amplitudes do not transfer.

Deployables are the second class. Litteken \citep{litteken_inflatable_2019} argues that launch-volume limits make inflatables the only viable route to the large pressurized volumes of human Mars missions, and reviews their heritage, from the 8.2 m TransHab to a 6.1 m Kevlar inflatable aeroshell. The only flow condition he quantifies is a 2014 test in Earth's atmosphere in which that torus deployed at \(\mathrm{M}\) = 4.08 and slowed to 2.54, a supersonic entry regime, not the surface wind a deployed habitat faces. Flexible-habitat experience is confined to orbit, with no validated surface data \citep{caiazzo_structures_2026}. A fully pressurized light structure behaves nearly like a rigid one: an inflatable NACA 0021 section of about 1 m chord gave lift and drag reasonably close to the standard section at 0.5--1.5 bar, against a dynamic pressure near 60 Pa, in terrestrial air at \(\mathrm{Re}\) = 6.51×10⁵ \citep{okda_testing_2020}. The alternatives were developed for vacuum or orbit: sublimate pressurization at 0.1--1 Pa \citep{chandra_modular_2018}, a trapped-air difference of 100 Pa \citep{sinn_design_2012}, and residual creases that cut the membrane modulus by up to two orders of magnitude \citep{schenk_review_2014}.

What sustained presence changes is therefore not the strength of the wind but the exposure attached to it. The design speeds in use are record maxima of 23.2 m/s (Viking 2), 25.9 m/s (Viking 1) and 27.76 m/s (InSight), combined in a worst case without return period, gust factor or wind safety factor \citep{soureshjani_martian_2023}, with 30 m/s in the CFD worst case \citep{janabadi_structural_2025}, and they face stays of 5--10 years \citep{amini_space-technological_2023}. With \(a \approx 240\) m/s these speeds give \(\mathrm{M} \lesssim 0.13\) and density variations of order \(\mathrm{M}^2/2 \lesssim 1\%\), so surface wind loading is an incompressible problem; compressibility matters for rotor tips, atmospheric entry and high-speed facilities (Sections 3.1--3.3), and the airfoil studies made for Mars treat rigid bodies \citep{aprovitola_flows_2024}. The dynamic pressure is small, about 9 Pa at 30 m/s and 0.020 kg/m³ (5.42 Pa in the URANS computation above); for light structures, gusts, statistics and structural coupling decide the outcome. The chain from atmospheric wind to design load breaks at several joints: atmospheric models differ from one another and from measurements by margins comparable to the load (Section 2.1), no return-period model covers the extreme tail (Section 2.3), and no study joins a flexible surface structure, a Martian-density flow and two-way coupling (Section 5.3).

\hypertarget{the-alien-environment-a-new-paradigm-for-wind-engineering}{%
\subsection{The Alien Environment: A New Paradigm for Wind Engineering}\label{the-alien-environment-a-new-paradigm-for-wind-engineering}}

Terrestrial wind engineering is calibrated on a fluid that Mars does not supply. Petrosyan et al. \citep{petrosyan_martian_2011} adopt a density of 1.5×10⁻² kg/m³ (1/80 of the terrestrial value) and a kinematic viscosity of 10⁻³ m²/s against 1.5×10⁻⁵ m²/s on Earth; Koning et al. \citep{koning_improved_2019} use 0.017 kg/m³. For an estimated value of 0.020 kg/m³ (1/60 of Earth), it gives about 9 Pa of dynamic pressure at 30 m/s against about 550 Pa at Terrestrial density. At equal size and speed \(\mathrm{Re}\) falls by a factor of 35 (Section 3.1): a 1 m body in a 10 m/s wind has \(\mathrm{Re} = UL/\nu\) of order 10⁴. Lissaman \citep{lissaman_low-reynolds-number_1983} placed the critical chord Reynolds number of the laminar separation bubble near 7×10⁴ and found no general predictive design method below about 3×10⁵; his mechanism transfers at matched \(\mathrm{Re}\), his numbers, for incompressible flow in terrestrial air, do not. Low \(\mathrm{Re}\) marks small and thin elements, not habitat-scale bodies (10 m at 30 m/s gives about 3×10⁵ with that viscosity; Section 3.1). Gravity, with a value of 3.72 against 9.81 m/s² \citep{spiga_elements_2011}, lowers the weight that stabilizes a light structure by only a factor of 2.6.

Compressibility matters for rotor tips, entry and high-speed facilities, not for the surface wind. Moreschi and Guardone \citep{moreschi_reynolds_2024} took \(a\) = 238 m/s and computed airfoil forces for Martian flight at \(\mathrm{M}\) = 0.1--0.6; Koning et al. \citep{koning_improved_2019} tabulated rotor-blade sections from \(\mathrm{M}\) = 0.10 to 0.90 at chord-based \(\mathrm{Re}\) of 10³--10⁴; and hypersonic entry runs at free-stream \(\mathrm{M}\) = 8.8--28.6 \citep{kroells_investigation_2025}. Surface wind is another regime: with \(U \lesssim 30\) m/s and \(a \approx 240\) m/s, \(\mathrm{M} \lesssim 0.13\) and the density variation, of order \(\mathrm{M}^2/2\), stays below 1\%. Mesoscale models such as MRAMS keep full compressibility for a planetary-scale reason: Rafkin and Michaels \citep{rafkin_mars_2019} found it necessary for the pressure signal of the diurnal tide.

The atmosphere that drives the wind also differs, though the contrast is easy to overstate. Spiga \citep{spiga_elements_2011} recast published theory, mesoscale and large-eddy simulations (LES) and orbital observations as a Mars--Earth comparison, arguing that low density and strong radiative control explain the intensity of Martian mesoscale events. The Martian LES he draws on (windless free convection) gave turbulent kinetic energy (TKE) of 10 and 18 m²/s² against 1.1 m²/s² in a terrestrial case, and a frictionless upper-bound estimate for one pair of profiles puts nocturnal downslope acceleration at three times the terrestrial value despite gravity 2.6 times smaller, because the near-surface inversion is 30 K against 5 K. Others put the contrast lower: Rafkin et al. \citep{rafkin_mars_2001} found TKE and vertical-velocity variance 2--3 times terrestrial in a 100 m LES, and bulk similarity on Viking and Pathfinder records gave mixed-layer scales 2--4 times larger \citep{martinez_characterization_2009}. The ratios refer to different quantities, and none is the turbulence intensity a design load takes as input (Section 2.2). Near the ground the surface layer is smoother and more laminar at a given wind speed \citep{petrosyan_martian_2011, read_martian_2017}. The afternoon convective layer is 7--8 km deep at low latitudes against 2--3 km on Earth \citep{petrosyan_martian_2011}, and radio occultation techniques gives depths of 2.6--11.5 km \citep{hinson_martian_2019}.

Models add slope flows that no lander has sampled, 25--30 m/s upslope and 35--40 m/s downslope at the Valles Marineris rims \citep{spiga_new_2009}, yet the same model reproduced afternoon gustiness at Viking and Pathfinder only with convective adjustment switched off and at its resolution missed the strongest Pathfinder gusts, up to 20 m/s. MRAMS simulates scales from 10 m to 1000 km with a fully compressible core and a lowest level 10--30 m thick, comparable with the 14--24 m height of the habitat envelope of Amini et al. \citep{amini_space-technological_2023}. It captures variations of density, wind and temperature but not the mean density and pressure, which needed an external factor of 1.053 in the Mars 2020 descent simulations.

Dust acts at several levels. In 50-sol GCM experiments with fixed dust, raising the optical depth from 0 to 5 intensified the mean circulation without negative feedback \citep{haberle_mars_1993}, whereas Mini-TES temperature fluctuations at Spirit and Opportunity showed no clear dependence on optical depth between about 0.6 and 1.4 \citep{mason_temperature_2021}. At the ground, Greeley et al. \citep{greeley_threshold_1980} measured in a low-pressure CO₂ tunnel a threshold friction velocity of 2.2 m/s at 5 mbar for 210 µm particles of a low-density simulant, against 0.22 m/s at 1 bar, with the threshold dynamic pressure nearly constant; they inferred that Viking winds near 10 m/s fell short of it, whereas 18 m/s sustained and 28 m/s gusts in the second global storm approached it. The nearly constant threshold dynamic pressure accounts for the density-driven rise; the tunnel reproduced Martian pressure and gas but not gravity, so the tenfold ratio is a result for that simulant (Section 2.4 compares later campaigns). In entry, dust erodes instead. For the 2.4 m Schiaparelli capsule Palmer et al. \citep{palmer_modeling_2020}, with one-way CFD, particle tracking and a material-response code, obtained stagnation-point recession of 2.1 mm under 2007 global-storm dust, 80\% of the thermochemical ablation, and noted that several damage correlations rest on projectiles two orders of magnitude larger than the 1--20 µm particles.

Two bodies of knowledge therefore exist, and they do not meet where a structure stands. Atmospheric science reports means, cycles and variances, not the gust statistics of a structural load; Martian aerodynamics has concentrated on rigid airfoils and rotors, and even at \(\mathrm{M}\) = 0.05 two-dimensional RANS failed in several cases to sustain reattachment at \(\mathrm{Re}_c\) = 3.4×10⁴ \citep{aprovitola_flows_2024}. Between them lies the regime of light structures: \(\mathrm{M} \lesssim 0.13\), \(\mathrm{Re}\) of 10⁴--10⁶ by size, radiatively driven convection and abrasive dust. The fluid groups (\(\mathrm{Re}\), and the mass ratio \(\mu^*\), about 60 times higher) change while the structural groups, which contain no property of the fluid, do not (Section 5.1). Hence the tension: a load of about 9 Pa at 30 m/s is small in absolute terms, but the air that loads a light structure also damps it (Section 4.2), and a proportionally small response does not follow. The remaining sections follow the chain from the atmosphere (Section 2) through low-density aerodynamics (Section 3) and surface structures (Section 4) to fluid--structure interaction (Section 5); Section 6 reads the reviewed evidence against the links of a design-load chain, and Section 7 draws the conclusions, collects the open gaps and states the question they leave open.

\hypertarget{scope-and-organization-of-the-review}{%
\subsection{Scope and Organization of the Review}\label{scope-and-organization-of-the-review}}

\begin{figure}
\hypertarget{fig:overview}{%
\centering
\includegraphics[width=1\textwidth,height=\textheight]{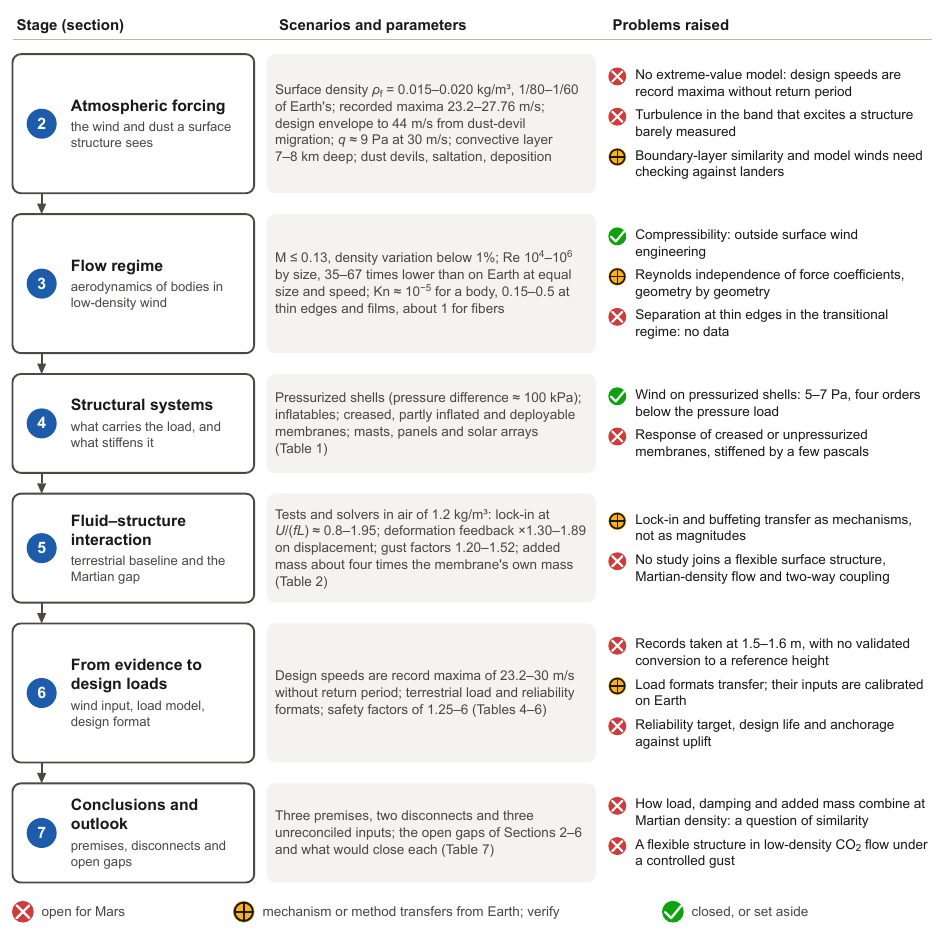}
\caption{Overview of the review: the stages of the argument, the scenarios and parameters each stage fixes, and the problems it raises, marked as open for Mars, transferable from Earth with verification, or closed or set aside. Values are those reviewed in the sections indicated.}\label{fig:overview}
}
\end{figure}

Figure~\ref{fig:overview} summarizes the review as a chain of stages, from the atmospheric forcing (Section 2) through the flow regime (Section 3) and the structural systems (Section 4) to fluid--structure interaction (Section 5), the design-load framework that the reviewed evidence supports (Section 6) and the conclusions (Section 7). For each stage it lists the scenarios and parameters that the stage fixes and the problems it raises, including those that the literature already closes and those that lie outside the scope, so that what is retained, and why, is visible from the start. The figure anticipates material reviewed later; the sections it cites give the sources.

Two sorting keys run through the text. The first is the type of structure. Table~\ref{tbl:structures} lists the structural families that the reviewed literature addresses, from pressurized shells, whose governing load is the internal pressure, to tensioned membranes, thin films and sensing elements, with the source of their stiffness, the evidence available for each and the wind problems that are retained or set aside. The second key is the reduced velocity \(U/(fL)\), the number of spans the wind travels during one cycle of vibration (Section 5.1). Table~\ref{tbl:regimes} orders the response regimes reported in the terrestrial literature along it, from the gust transient of a stiff structure through lock-in to buffeting and the threshold instabilities, with the damping, mass ratio and added mass that govern each and what of each transfers to Mars. Rotors, flight and entry lie outside the scope (Section 1.2), and with them the wind turbine considered as an energy source in Section 1.1.

\begin{longtable}[]{@{}
  >{\raggedright\arraybackslash}p{(\columnwidth - 8\tabcolsep) * \real{0.22}}
  >{\raggedright\arraybackslash}p{(\columnwidth - 8\tabcolsep) * \real{0.22}}
  >{\raggedright\arraybackslash}p{(\columnwidth - 8\tabcolsep) * \real{0.26}}
  >{\raggedright\arraybackslash}p{(\columnwidth - 8\tabcolsep) * \real{0.20}}
  >{\raggedright\arraybackslash}p{(\columnwidth - 8\tabcolsep) * \real{0.10}}@{}}
\caption{Structural families addressed in the reviewed literature: source of stiffness, evidence available, and the wind problems retained or set aside.\label{tbl:structures}}\tabularnewline
\toprule
Structure (source of stiffness) & Evidence reviewed & Wind problems retained & Set aside, and why & Sections \\
\midrule
\endfirsthead
\toprule
Structure (source of stiffness) & Evidence reviewed & Wind problems retained & Set aside, and why & Sections \\
\midrule
\endhead
Pressurized rigid shell of printed regolith, concrete or basalt (internal pressure, about 100 kPa) & static finite-element design under pressure and self-weight; computed wind pressures of 5.42 Pa at 30 m/s and 6.70 Pa at 25.9 m/s & light appendages (an anti-dust-settling membrane drew 74 of 293 N of drag); natural frequencies and gust response not reported & wind as a load on the shell: four orders below the pressure & 1.1, 4.1, 6.3 \\
\rowcolor{tablestripe}Fully pressurized inflatable habitat, section or wing (gas pressure) & an inflatable NACA 0021 section close to the rigid one at 0.5--1.5 bar; an inflatable wing at its 41.4 kPa design pressure & none at full pressure, where one-way coupling may suffice; root buckling at a third of the design pressure & wind as the governing load & 1.1, 4.2, 5.1, 5.2 \\
Partially inflated, creased, deploying or unpressurized membrane or boom (a few pascals of inflation; creases cut the modulus up to 100-fold) & vacuum and orbit only; sublimate pressurization at 0.1--1 Pa, trapped air at 100 Pa & gas-supplied stiffness of the order of the 5--9 Pa wind pressure; large deformation, where solvers are least reliable & --- & 4.2, 5.2 \\
\rowcolor{tablestripe}Single-axis solar tracker array (torsion) & 2D RANS with a torsional model, 1:10 scale, terrestrial air & lowest critical speeds in the windward rows; the leading-edge vortex mechanism may persist on Mars & speeds and amplitudes: two-dimensional, terrestrial, with no Reynolds number reported & 1.1 \\
Mast, strut or cable & Knudsen number only & --- & rarefaction: \(\mathrm{Kn}=4\times10^{-4}\)--\(10^{-3}\), continuum & 3.2 \\
\rowcolor{tablestripe}Solar panel and fan-fold array (Phoenix) & a flapping mode near 1.4 Hz inferred from one blurred image; coverglass tests in a low-pressure tunnel & flapping mode not simulated; dust occultation, dominant below 50 m/s in the tunnel & abrasion, which appears only above 85 m/s & 2.4, 5.3 \\
Tensioned or air-supported membrane: roof, dome, hypar, vault (tension or internal overpressure) & tunnel tests and coupled solvers in air of 1.2 kg/m³ or denser & lock-in with collapsing damping; buffeting; deformation feedback and gust amplification; no measured magnitude transfers (\(\mathrm{Ca}_f\) about 60 times smaller, \(\mu^*\) about 60 times larger on Mars) & --- & 4.2, 5.1--5.3 \\
\rowcolor{tablestripe}Thin film or membrane edge & Knudsen number: 0.15--0.20 on a 50 μm thickness, 0.3--0.5 at 20--25 μm & separation and shedding at the edge in the transitional regime: no data & --- & 3.2 \\
Sensing element, fiber or wind tell (fiber elasticity and gravity) & damped-oscillator model of the Phoenix Telltale, calibrated at low pressure under terrestrial gravity & \(\mathrm{Kn}\) about 1 for a 10 μm fiber; a 3 Hz resonance that amplifies wind fluctuations 6.5-fold & --- & 3.2, 5.3 \\
\rowcolor{tablestripe}Inflatable decelerator (aeroshell) & coupled LES--finite elements against a blowdown test at \(\mathrm{M}=0.3\) in air, with a fitted modulus (700 against 500 MPa) & the wake-forced mechanism and the coupling method transfer & frequencies, moduli and loads, which belong to another \(\mathrm{Ca}_f\) and \(\mu^*\); entry lies outside the scope & 5.1, 5.3 \\
\bottomrule
\end{longtable}

\begin{longtable}[]{@{}
  >{\raggedright\arraybackslash}p{(\columnwidth - 10\tabcolsep) * \real{0.12}}
  >{\raggedright\arraybackslash}p{(\columnwidth - 10\tabcolsep) * \real{0.15}}
  >{\raggedright\arraybackslash}p{(\columnwidth - 10\tabcolsep) * \real{0.22}}
  >{\raggedright\arraybackslash}p{(\columnwidth - 10\tabcolsep) * \real{0.17}}
  >{\raggedright\arraybackslash}p{(\columnwidth - 10\tabcolsep) * \real{0.24}}
  >{\raggedright\arraybackslash}p{(\columnwidth - 10\tabcolsep) * \real{0.10}}@{}}
\caption{Response regimes reported in the terrestrial literature, ordered by reduced velocity \(U/(fL)\), with the parameters that govern each and what transfers to Mars.\label{tbl:regimes}}\tabularnewline
\toprule
Regime & \(U/(fL)\) & What happens & Governing parameters & Evidence, and what transfers to Mars & Sections \\
\midrule
\endfirsthead
\toprule
Regime & \(U/(fL)\) & What happens & Governing parameters & Evidence, and what transfers to Mars & Sections \\
\midrule
\endhead
Air as mass and damping (all regimes) & any & membranes vibrating in air have lower natural frequencies and higher damping than in vacuum; the added mass of a 10 × 20 m membrane of 2 kg/m² was about four times its own mass & added mass, aerodynamic damping, mass ratio \(\mu^*\) & Mars lies between air and vacuum; the same added-mass coefficient would give about 0.14 kg/m²; no reviewed source measures the Martian range & 4.2, 5.1 \\
\rowcolor{tablestripe}Gust transient of a stiff structure & 0.12 (6 × 6 m hypar, \(f_1=14.25\) Hz) & deflection of 9 mm against 3.9 mm quasi-steady; two-way coupling needed for the transient, static analysis sufficient for the mean & gust amplitude and rise, \(f_1\) & terrestrial air only, not compared with a measurement & 5.2 \\
Lock-in (vortex-induced resonance) & 0.8--1.0, 1.37 and 1.95 on membranes; destabilizing damping beyond about 1.0--2.0 in forced LES & shedding locks onto a mode; the amplitude jumps, the dominant mode changes and the damping falls toward zero (on a closed saddle, from 3.43\% to 0.37\% on the approach) & \(\mathrm{St}\) (0.16--0.44 behind a hemisphere), reduced velocity, damping, \(\mu^*\) & \(\mathrm{St}\) and \(U/(fL)\) transfer with the geometry, speeds do not; whether lock-in occurs at prototype similarity is open & 4.1, 5.1, 5.3 \\
\rowcolor{tablestripe}Buffeting (random gust response) & outside the lock-in window & the structure responds to turbulence without settling on a mode; models closest to prototype similarity buffet & turbulence intensity, gust response factor, deformation feedback; quasi-steady theory that excludes shedding & gust factors of 1.20--1.52 and deformation factors of 1.30--1.89 on displacement, in air; deformation feedback should weaken at the Martian \(\mu^*\), gust amplification should not; Martian gust statistics are missing & 5.1, 5.2, 6.1, 6.2 \\
Threshold instability (divergence, flutter, torsional) & above a critical speed, not a window & damping vanishes or turns negative: divergence of a gas holder at 34 m/s only with coupling (first-mode damping from 0.65\% to 0.018\%); computed flutter of membrane wings; torsional instability of tracker rows & damping, mass ratio, stiffness & no reviewed source examines coalescence flutter and lock-in on one structure; every threshold was obtained in terrestrial air & 1.1, 5.1, 5.2 \\
\bottomrule
\end{longtable}

\hypertarget{the-martian-atmospheric-forcing-characterizing-the-environment}{%
\section{The Martian Atmospheric Forcing: Characterizing the Environment}\label{the-martian-atmospheric-forcing-characterizing-the-environment}}

\hypertarget{global-and-mesoscale-circulation}{%
\subsection{Global and Mesoscale Circulation}\label{global-and-mesoscale-circulation}}

General circulation models (GCMs) set the baseline picture of Martian circulation. At solstice, Mars's meridional overturning is a single cross-equatorial Hadley cell between 30°S and 30°N; at equinox it splits into two weaker, symmetric cells. The NASA Ames Mars GCM (7.5°x9° grid, 13 sigma levels, top near 47 km) reproduced this seasonal switch, with winter-hemisphere jets to 120 m/s near the model top against 60 m/s in summer and peak Hadley mass flux near 1.0e10 kg/s \citep{haberle_mars_1993}. Raising dust opacity from 0 to 5 intensified the mean circulation with no negative feedback, yet the same coarse grid underpredicted the observed 1977 polar warming by 40-80 K \citep{haberle_mars_1993}.

The same GCM also resolves deep extratropical eddies superimposed on this mean state, and both peak close to the model's sponge layer. Large quasi-stationary eddies, forced mainly by topography, spanned the surface to the model top at zonal wavenumbers 1-2 (Barne's clasiffication), with wind amplitudes of 25-30 m/s aloft against 10-20 m/s below 10 km; southern winter stayed wavenumber-1 while northern winter shifted from wavenumber-2 to a quasi-resonant wavenumber-1 as dust grew, and simulated temperature amplitudes of 1-2 K matched Viking IRTM near Ls\textasciitilde0 \citep{barnes_mars_1996}. A companion analysis of transient baroclinic eddies found wavenumbers 1-4, periods of 1.5-20 days, phase speeds of 5-30 m/s, and simulated wind variance at Viking Lander 2 of 18-55 m2/s2 against an observed 7-21 m2/s2 \citep{barnes_mars_1993}.

Mesoscale models downscale GCM boundary conditions onto terrain. MRAMS, a non-hydrostatic, compressible model forced every 6 h by NASA Ames GCM output, reproduced Pathfinder-site temperature to within about 5 K and showed that a 1 km ridge under a 10 m/s background wind accelerates near-surface flow past three times the mean value, enough to raise dust; a nested large-eddy simulation (LES) gave boundary-layer turbulence 2-3 times more vigorous than on Earth but with heat fluxes an order of magnitude smaller --- though the slope-flow and crater cases stay idealized and unchecked against wind data \citep{rafkin_mars_2001}. A later retrospective on MRAMS notes it still cannot constrain mean pressure and density by itself, needing an external 1.053 correction for Mars 2020, and that boundary updates coarser than \textasciitilde1 h risk aliasing the thermal tide \citep{rafkin_mars_2019}.

The LMD Martian Mesoscale Model couples the compressible ARW-WRF core to full LMD-GCM physics and uses that GCM to force its own boundaries; it matched the Viking 1/Pathfinder diurnal cycle only once convective adjustment was switched off, predicted Valles Marineris slope winds of 25-30 m/s (anabatic) and 35-40 m/s (katabatic), and produced a persistent +20 K nighttime warm ring at Olympus Mons's foot from adiabatic compression --- never verified in situ, since no lander has sat on such terrain \citep{spiga_new_2009}. This intensity is attributed to Mars's thin, radiatively controlled atmosphere: katabatic acceleration runs three times the terrestrial value despite gravity three times weaker, and daytime convective turbulence is an order of magnitude more vigorous \citep{spiga_elements_2011}.

Whether this machinery converges on a usable near-surface forecast at one site is separate. The clearest test is the pre-landing Jezero Crater intercomparison: nine simulations from seven GCM and mesoscale models (120-300 km low-resolution grids, 1.4-10 km nested) agreed on the seasonal pressure and temperature cycle --- minimum pressure at Ls\textasciitilde145° (Mars's areocentric solar longitude), maximum at Ls\textasciitilde250°, peak temperature at the Ls\textasciitilde180° equinox rather than the summer solstice, within 10° of Ls across models --- but diverged sharply on wind, with annual maximum speeds from 11 to 19 m/s and roughness length spanning a factor of four, 0.0074-0.030 m, in a dust-storm-free year \citep{newman_multi-model_2021}. Thermodynamics downscale consistently; wind does not.

Checked against real surface measurements, the same gap reappears. REMS (Rover Environmental Monitoring Station) wind data from MSL's Bagnold Dunes campaign established a robust diurnal reversal --- upslope northwesterlies by day, downslope southeasterlies by night --- that MarsWRF (\textasciitilde490 m grid) reproduced in pattern but underpredicted in speed by 2-4 m/s, with an easterly rather than westerly daytime component and no 09:00 peak; coarsening the vertical grid recovered that peak at the cost of unrealistically weak nighttime wind, leaving the momentum-mixing problem unresolved and the Namib dune itself unresolved, its lee measurably blocking the wind \citep{newman_winds_2017}.

The clearest look at the vertical structure a habitat sits in comes from an entry vehicle, not a model. Fitting Perseverance's reconstructed descent trajectory over Jezero, without an onboard wind sensor, recovered an 11-layer wind profile with strong shear --- an easterly maximum near 40 m/s at 7 km and a westerly maximum of 24-25 m/s at 3 km, falling to 12 m/s below 2.2 km --- cross-checked near the surface via the heat-shield impact's ejecta cloud (5.4 m/s, from the south-southeast) \citep{paton_inferred_2024}. The Mars Climate Database, LMD, and MarsWRF matched this profile near the surface and above 10 km but failed through the intervening 2-10 km layer, tentatively attributed to unresolved topographic forcing \citep{paton_inferred_2024}.

MarsWRF runs forced by five Mars years (MY 29-33) of orbital dust/ice retrievals placed the tallest orographic mixing layers, 8-11 km, over Olympus Mons, Alba Patera, and Tharsis \citep{guha_dust_2021}, and in-situ MEDA/RDS (Mars Environmental Dynamics Analyzer's Radiation and Dust Sensors) monitoring at Jezero confirmed frequent, unusually dusty convective vortices whose gust fronts can lift dust over areas an order of magnitude larger than the biggest imaged dust devil \citep{noauthor_dynamic_nodate}. LES nested in comparable boundary conditions confirmed this sub-grid motion is far from passive, with turbulent kinetic energy of 10-26 m2/s2 and vertical velocities to 20 m/s \citep{spiga_structure_2010}, and that dust concentrated in updrafts can deepen the boundary layer instead of suppressing it, reversing the coarser-resolution response \citep{wu_large_2021}.

Together, this evidence marks what the GCM/mesoscale hierarchy gets right --- the mean meridional circulation, the seasonal thermodynamic cycle, and the qualitative pattern of terrain-driven flow --- and what it does not: a defensible near-surface wind magnitude and direction at the scale of one landing site or habitat footprint. Missing is a validated wind envelope for the 2-10 km transition layer and for sub-kilometre obstacles, where inter-model spread (11-19 m/s) and model-observation offsets (2-4 m/s, wrong quadrant) rival the design loads themselves. It matters because a habitat's structural and aerodynamic margins are set by this near-surface wind, not the zonal-mean jet. Closing it needs systematic entry-descent-style wind reconstructions, as Perseverance provided incidentally, repeated deliberately across sites and seasons, paired with habitat-scale LES and a common, validated roughness input across models.

\hypertarget{the-planetary-boundary-layer-and-surface-turbulence}{%
\subsection{The Planetary Boundary Layer and Surface Turbulence}\label{the-planetary-boundary-layer-and-surface-turbulence}}

A bulk-similarity analysis of Viking Lander 1, Viking Lander 2 and Pathfinder records anchors the standard picture of the Martian boundary layer, which two review syntheses reproduce rather than derive afresh. Applying Monin-Obukhov surface-layer and Deardorff-type mixed-layer similarity theory to those records, Martinez et al. \citep{martinez_characterization_2009} obtained a friction velocity of 0.25-0.50 m/s, a Monin-Obukhov length of -7 to -40 m, a mixed-layer depth near 6 km, and a convective velocity scale of 2-4.5 m/s; Petrosyan et al. \citep{petrosyan_martian_2011} and Read et al. \citep{read_martian_2017} tabulate nearly the same values (0.4 m/s, -17 m, 6-8 km, 4-6.5 m/s), crediting the convective-velocity figure to that same estimate rather than deriving it independently. Every application transplants relations calibrated on Earth into a different atmosphere, and the transplant holds unevenly: surface-layer scales sit close to Earth's (friction velocity \textasciitilde0.3 m/s), but mixed-layer depth and convective velocity run two to four times higher than Earth's 0.2-2 km and sub-2 m/s. The surface layer, where the coefficients were fitted, seems to hold; the deeper, radiatively distinct mixed layer is where the transplant is least tested.

That radiative environment does more than deepen the layer: net longwave flux, not surface sensible heat flux, dominates the near-surface budget, so the daytime turbulent heat flux reverses sign near the ground, cooling rather than warming the lowest air; the surface layer is also smoother and more laminar than Earth's for the same wind speed, a lower roughness Reynolds number \citep{petrosyan_martian_2011, read_martian_2017}. Martinez et al. \citep{martinez_martian_2013} closed the loop with a full turbulent-kinetic-energy budget: shear production and dissipation dominate the surface layer (both \textasciitilde0.1 m2/s3), with anisotropic turbulence (horizontal fluctuations \textasciitilde4 times the vertical), while the mixed layer is buoyancy-dominated (\textasciitilde0.004 m2/s3) and nearly isotropic; an unattributed imbalance term absorbs 25-30\% of the dominant terms in both, a residual the bulk method cannot decompose into advection, shear or pressure redistribution.

Large-eddy simulation reproduces this deep convection from first principles and explains part of its spatial spread. Spiga et al. \citep{spiga_structure_2010} matched five simulated cases against Mars Express radio-occultation profiles, reproducing regional boundary-layer depth within 500 m and mixed-layer potential temperature within 2 K in three of five cases, with vertical velocities to 20 m/s, turbulent kinetic energy to 26 m2/s2 and heat flux to 2.7 K m/s in the deepest, 9 km case. Their proposed mechanism, a ``pressure effect'', holds that radiative heating is nearly elevation-independent, so mixed-layer potential temperature scales with inverse surface pressure rather than local insolation. Hinson et al. \citep{hinson_martian_2019} analyzed 114 independent radio-occultation profiles spanning 55°N-14°S over two Mars years and found a related but distinct regularity, a linear dependence of mixed-layer potential temperature on surface forcing (slope \textasciitilde0.7); a companion mesoscale simulation, centered on Isidis Planitia and validated against its 17 Isidis-region profiles, showed topographic circulation at the basin rim can modulate boundary-layer depth by an amount rivaling that forcing.

This heterogeneity recurs wherever it has been checked independently. Near-surface temperature fluctuations recorded by Mini-TES on the Mars Exploration Rovers reached 10 K at the surface and about 8 K aloft, peaking near midday and dipping to a minimum near 17:00 before a modest sunset uptick from forced convection \citep{mason_temperature_2021}; InSight's continuous pressure and wind record at Elysium Planitia added a diurnal pressure-spectrum slope near -1.7, close to Earth's, not Kolmogorov's -7/3, and a third, previously unrecognized ``quiet'' turbulent regime after sunset \citep{banfield_atmosphere_2020}; and slope flow dominated the diurnal wind cycle observed at Gale crater \citep{viudez-moreiras_gale_2019}, much as topography does at Isidis. A nine-simulation, seven-model pre-landing forecast predicted Jezero's convective-vortex activity would exceed InSight's and far exceed Gale's \citep{newman_multi-model_2021}; Perseverance's record confirmed the ranking but added an unpredicted puzzle: Jezero's vortices proved far dustier than InSight's despite similar number and intensity, with local dust lifting needing \textasciitilde15 m/s tangential wind and a 2.6 Pa core pressure drop, and rare gust fronts lifting dust over areas ten times the biggest imaged dust devil \citep{noauthor_dynamic_nodate}.

The clearest advance beyond mean-field similarity comes from turning the SuperCam microphone on Perseverance into a turbulence sensor. Calibrating its sound pressure level against MEDA wind, a power law near U\^{}4 above a \textasciitilde2 m/s threshold, Stott et al. \citep{stott_wind_2023} obtained the first near-continuous, 0.01 s wind series on Mars (RMS error 1.3 m/s) and used it to isolate a nocturnal turbulence-intensity episode of 0.17 attributable to mechanical shear rather than buoyancy, distinct from the daytime, radiatively correlated regime seen at InSight. Extending the same instrument into the dissipation range across 1000 sols, Stott et al. \citep{stott_dissipation_2026} obtained a Kolmogorov microscale of 0.005-0.03 m and a dissipation rate of 0.0001-1 m2/s3, with inertial-range slopes near -1.5 to -1.6, close to Kolmogorov's known slope of value -5/3, and consistent with the 7 mm-2 cm range estimated earlier from a surface-layer formula \citep{petrosyan_martian_2011}. Critically, neither a 1 mm nor a 1 cm roughness length lets Monin-Obukhov similarity theory reproduce the full spread of the dissipation-rate distribution or its absence of diurnal variation: the theory anchoring the surface-layer scales above does not fully close for Mars, a result specific to this dissipation test rather than the separate Deardorff-type mixed-layer closure behind the depth and convective-velocity scales reported earlier.

Two structural gaps follow. First, every friction velocity and dissipation rate above is inferred through a similarity closure or, at best, a dune-shape inversion (friction velocity \textasciitilde3.0 m/s at Arkhangelsky crater, cruder than a direct flux measurement) \citep{kok_physics_2012}; no lander has carried a fast, multi-axis sensor for eddy-covariance flux. CFD siting studies show why: an anemometer must sit at a fixed elevation, at least 0.8 lander radii away, to hold mean-velocity bias below 2\%, and even then two of five Reynolds-stress components resist correction from that one point \citep{lenoir_accommodation_2011}; probes built for Mars densities still need bespoke aerodynamic verification, including water-tunnel tests that only approximately extend a terrestrial validation Reynolds number down to the few-thousand value relevant on Mars \citep{banfield_insight_2018}. Second, the mean field is a poor guide to the turbulence-distribution tail governing gust loads and dust entrainment: convective vortices at InSight produced pressure drops of 1-9 Pa and gusts of 14-31 m/s, yet three-quarters fell below Baker's \textasciitilde25 m/s saltation threshold \citep{baker_vortex-dominated_2021}, a threshold sensitive to whether entrainment is by direct fluid lift or impact splash: on Mars the impact-to-fluid threshold ratio is only \textasciitilde0.1, an order of magnitude below Earth's 0.8 \citep{kok_physics_2012}, and mechanisms besides shear, pressure-gradient lifting and thermophoretic pumping among them, may also contribute, though which, if any, matter outside the laboratory remains undetermined \citep{neakrase_particle_2016}; discriminating it would need simultaneous fast-response core-pressure and particle-flux measurements inside an active vortex, not yet flown on Mars. Viking Lander 1's 350-sol reconstruction extends the surface wind record furthest, but only its semidiurnal component shifted from topographic to tidal control by sol 210, the diurnal wind staying topographic throughout \citep{murphy_observations_1990}; even so, it reports wind vectors, not the similarity scales, spectra and dissipation rates built up here.

\hypertarget{extreme-wind-phenomena-dust-devils-and-convective-gusts}{%
\subsection{Extreme Wind Phenomena: Dust Devils and Convective Gusts}\label{extreme-wind-phenomena-dust-devils-and-convective-gusts}}

Structural wind loads on Mars are set less by the seasonal-mean circulation than by short, high-amplitude events: convective vortices, formed in the daytime convective boundary layer described above \citep{petrosyan_martian_2011, read_martian_2017}, the dust devils some of them raise, and a separated class of non-vortical gusts. At InSight's Elysium Planitia site, Spiga et al. \citep{spiga_study_2021} combined 400 sols of continuous pressure, wind and temperature records with eight large-eddy simulations and found more than 6000 pressure drops deeper than 0.35 Pa following a power-law distribution of exponent 3.4 ± 0.3, matched by an exponent near 4 in the simulations, with the seasonal vortex count tracking ambient wind advection rather than surface-to-air temperature gradient or surface temperature. Lorenz et al. \citep{lorenz_whirlwinds_2021}, cataloguing 853 pressure drops above 0.8 Pa at the same site, found pressure profiles skewed roughly threefold toward slower onset than decay --- attributed to tilted advection of the vortex by ambient wind --- and recorded the deepest drop yet measured on Mars, 9.18 Pa on sol 65. Occurrence is thus well constrained statistically; a validated worst-case extrapolation from this power-law tail remains absent.

Vortex passage is also the sole driver of surface change at the site. Charalambous et al. \citep{charalambous_vortex-dominated_2021} combined image differencing, seismic ground-tilt, magnetometry and solar-array currents over 400 sols to show that dust removal, granule creep and rare saltation occur only during early-afternoon vortex passages, concentrated on rougher terrain; the two saltation events measured (peak winds 30.5 and 31.5 m/s) roughly match the classical Shao and Lu fluid threshold used by the author, but the more frequent sub-threshold dust and granule detachment is attributed to heterogeneous aerodynamic roughness (1e-4 to 1e-2 m across the site) rather than a failed threshold model. Three subsequent Mars years of HiRISE monitoring found no organized bedform migration (upper limit \textasciitilde0.15 m per Earth year), showing vortex-driven transport does not build bedforms \citep{baker_vortex-dominated_2021}. Yet despite \textasciitilde1000 vortex encounters and that same sol-65 event in InSight's first 220 sols, no dust devil was ever photographed there, even as nearby tracks formed at a rate an order of magnitude above pre-landing prediction (0.57 tracks per sol per km\^{}2) \citep{banfield_atmosphere_2020} --- a vortex catalog alone does not predict visible dust-devil incidence.

Models had predicted Jezero would be more vortex-active than InSight and far more so than Gale \citep{newman_multi-model_2021}; Perseverance's record complicates the picture further. Viúdez-Moreiras et al. \citep{viudez-moreiras_winds_2022} fit Weibull distributions to wind from MEDA, Perseverance's meteorological package, and found Jezero's mean wind systematically calmer than InSight's (scale parameter c = 3.57 m/s against 6.20 m/s for the full record from TWINS, InSight's wind sensor), yet its extremes are dominated by turbulence and vortex passage rather than sustained wind: peak speeds during vortex encounters ranged 2-24 m/s, up to 9.2 times the pre-event background, a diurnal pattern also visible in independent microphone-derived gustiness statistics \citep{stott_wind_2023}. Combining MEDA, radiometry, imaging and the SuperCam microphone with large-eddy simulation over 216 sols, a companion analysis found Jezero's vortices markedly dustier than InSight's despite comparable number and intensity; surface-property differences --- roughness, cohesion, particle size, dust aggregation --- are proposed but untested, with no comparative measurement yet separating the two sites' dust reservoirs \citep{noauthor_dynamic_nodate}. Local dust lifting appeared only above roughly 15 m/s tangential wind and a 2.6 Pa core pressure drop, and a single gust-front event on sol 117 lifted dust over more than 4 km\^{}2, ten times the area of the largest imaged dust devil --- evidence that non-vortical gusts can rival dust devils as a background dust-lifting mechanism \citep{noauthor_dynamic_nodate}.

What lifts that material inside a vortex remains only partly resolved, and Earth evidence does not translate directly. Balme and Greeley \citep{balme_dust_2006}, synthesizing decades of terrestrial and Martian dust-devil observations, found the two populations morphologically similar and comparably over-pressured and over-heated, but stressed that Mars's mean surface pressure demands far higher wind speeds to entrain the same grain size; they found no evidence that dust devils trigger global storms, only that they plausibly sustain the background haze. Neakrase et al. \citep{neakrase_particle_2016} argue that Greeley's single ``P-effect'' is really a combination of shear, core-pressure gradient, thermal creep and grain electrification; because shear alone suffices to lift material on Earth, they suggest the pressure- and thermal pathways matter more at Mars's lower density --- a translation the review flags as plausible, not demonstrated, since no in-situ measurement has separated the mechanisms inside an actual vortex. Illumination itself modulates the balance: drop-tower experiments show that abruptly shadowing a dust bed amplifies ejection mass rate by a factor of 10 ± 4, with the one analyzable parabolic-flight run giving a consistent 15, which the authors scale --- for a dust devil of optical depth 0.1 and wind 5\% above threshold --- to a Martian amplification of 4.4, an extrapolation flagged as uncertain since the experiment was not run at Martian pressure or gravity \citep{kuepper_amplification_2016}.

Regional and global dust storms form a distinct category of extreme event, radiatively rather than mechanically driven and acting well above the surface layer relevant to structural load. A regional storm's surface disappearance precedes the resulting dust increase in the 20-30 km layer by 2-4 degrees of solar longitude, a lag attributed to the gradual growth of the daytime convective boundary layer \citep{guha_analysing_2019}; a global event injects dust to substantially greater and more delayed altitudes (\textasciitilde40-50 km, briefly reaching \textasciitilde75 km at its peak, against \textasciitilde25-35 km) and warms the atmosphere roughly three times as much (\textasciitilde30 K against \textasciitilde10 K) \citep{guha_analyzing_2022}. Neither study reports a near-surface wind signature, so the coupling of these storms to the gust and vortex statistics above is asserted more often than measured.

No return-period or exceedance-probability framework spans any of this. Site-specific Weibull fits exist, from c = 2.6 to 7.45 m/s across quiescent and windy periods at Viking Lander 2 \citep{lorenz_martian_1996} to c = 8.12 m/s at Gale's windiest hour \citep{viudez-moreiras_gale_2019-1}, but none separately models the vortex and gust-front tail shown above to dominate the true extremes, and none extends to an exceedance probability over a design life. Orbital imagery adds an indirect constraint on the upper end: Bickel et al. \citep{bickel_dust_2025} measured the migration of 373 of 1039 dust devils in CaSSIS and HRSC images and found movement and associated winds up to \textasciitilde44 m/s (means of \textasciitilde11 and \textasciitilde18 m/s by two methods), with derived wind stresses exceeding global-circulation-model predictions; these are vortex translation speeds, not anemometer records at a stated height. Synoptic-scale extremes aloft only widen the range a structure must survive: trajectory reconstructions from jettisoned entry hardware found descent winds below 8 m/s at every site but Phoenix, where a tailwind exceeding 20 m/s was needed to match the hardware's dispersal \citep{paton_measurement_2018}, and modeled baroclinic eddies reach phase speeds to 30 m/s over days \citep{barnes_mars_1993} --- extremes with no established relation to the surface vortex population. Closing this gap needs a single extreme-value model fit jointly to the vortex power-law tail, the gust-front statistics and these rarer synoptic outliers, across a full Martian year at more than the two sites now available.

\hypertarget{aeolian-dynamics-dust-lifting-transport-and-deposition}{%
\subsection{Aeolian Dynamics: Dust Lifting, Transport, and Deposition}\label{aeolian-dynamics-dust-lifting-transport-and-deposition}}

Sand and dust transport, not the mean wind, turns Mars's wind into a structural load and a degradation agent: it sets the abrasive flux, the deposition on solar arrays, and the erosion a heat shield absorbs in a dust storm. Kok et al. \citep{kok_physics_2012} showed that steady-state saltation is dominated by splash rather than direct aerodynamic lift. The same splash physics gives an impact-to-fluid threshold ratio of order 0.1 on Mars against 0.8 on Earth. That is why Martian saltation, once started, needs far less wind to continue than to begin. Kok \citep{kok_difference_2010}, applying the COMSALT model to Mars, confirmed the gap directly: the impact threshold sits a full order of magnitude below the fluid threshold, producing a hysteresis whereby a gust can sustain saltation long after the wind drops below what triggered it, and predicting minimum barchan dune sizes only an order of magnitude larger than Earth's (about 100 m against 10 m) --- though the loose-sand assumption breaks down below 100-150 μm, where cohesion competes with gravity.

That hysteresis only matters if the fluid threshold is known, and low-pressure tunnels disagree by more than a factor of two on where it sits. Greeley et al. \citep{greeley_threshold_1980}, testing a 95\% CO2/5\% air mixture in MARSWIT, found the friction-velocity threshold on Mars roughly ten times Earth's for the same grain size (2.2 against 0.22 m/s at 210 μm) and a nearly constant threshold dynamic pressure from 1 bar to 4 mbar; by their own account, the further inference that Viking-era winds neared saltation threshold only in the second of the two 1977 global dust storms is merely a preliminary estimate resting on assumed roughness, not measured friction velocity. Revisiting MARSWIT with buoyancy-similitude sand and a stricter threshold definition --- sporadic ``cascading'' motion rather than continuous transport --- Swann et al. \citep{swann_experimentally_2020} obtained thresholds 1.6-2.5 times lower than the Bagnold and Iversen-White models long used for Mars; converted to wind speed, those lower thresholds (15.1-19.5 m/s for 200 μm sand) are exceeded by winds recorded at Viking Lander 2 (23 m/s) and Curiosity's REMS (20 m/s), resolving transport that older models judged sub-threshold. This two-fold, same-facility gap is definitional, not measurement error, and propagates into any threshold-keyed abrasion estimate.

Dust itself follows a distinct lifting physics tied to particle scale. White et al. \citep{white_aeolian_1997}, using sub-10 μm surrogate clay in MARSWIT, never reached a sustained suspension threshold at constant wind --- only a time-dependent onset, lower over a pebble-roughened floor (2.0 m/s) than a smooth one (2.5-3.2 m/s), implying rocky terrain resuspends dust before smooth plains do; extrapolating the rough-floor rate under an arbitrary 5\%-surface assumption, they estimated a global suspension flux of order 10,000 metric tons per second. Settling is as scale-dependent as lifting. Because the mean free path (4.6--30 μm at 2--13 mbar) exceeds the size of fine dust, Stokes' law must be corrected for slip; direct measurements on more than 10,000 particles at 13.2--218.6 mbar confirm the correction to within about 5\%, and with it a 1 μm grain settles 10--100 times faster on Mars than on Earth, while coarse dust settles at similar rates \citep{alvarez_direct_2024}. The measurements were made in air with ideal spheres, and asphericity slows settling by 5--20\% on Earth. Küpper and Wurm \citep{kupper_thermal_2015} isolated a second mechanism: illuminating a dust bed in a low-pressure tunnel with an infrared laser, they showed insolation-driven thermal creep builds a subsurface overpressure that lowers the entrainment threshold by 4-19\% at maximum Martian insolation, depending on whether gravity or cohesion dominates --- a range, since their data cannot separate the two limits, obtained by analytically rescaling an air-tunnel result rather than reproducing Martian gravity or CO2.

That transport regime leaves a morphological signature. Alvarez et al. \citep{alvarez_ripples_2025}, evolving flat sediment beds across four chamber densities down to 0.06 kg/m3 in MARSWIT, found that small impact ripples and large ripples arise from distinct bed instabilities rather than the small merging into the large: the large ripples formed far faster than coalescence would allow and carried over 40\% of total sand flux against roughly 10\% for the small ones, and their wavelength matched drag-ripple theory --- the best evidence yet that Mars's 1-2 m ripples are drag, not impact, ripples, though only by extrapolation: the tunnel ran at terrestrial gravity, and even its lowest tested density (0.06 kg/m3) is about three times Mars's real mean (\textasciitilde0.02 kg/m3). The vortex-driven redistribution treated in depth above \citep{charalambous_vortex-dominated_2021, baker_vortex-dominated_2021} is the complementary case: it moves material locally but builds no organized bedform over three Mars years, so this ripple-forming transport needs sustained, threshold-exceeding wind, not convective gusts.

Once airborne or disturbed, dust degrades in-service hardware through two largely independent mechanisms. In a water tank, far from Mars conditions, Eames and Dalziel \citep{eames_dust_2000} isolated hydrodynamic (as opposed to ballistic) resuspension: a sphere's wake vortex, not its impact, resuspends bed dust past a particle-Shields-number criterion (about 3.0 for particle Reynolds numbers above unity, rising as Rep\^{}-1/2 below it), and a thick disturbed layer organizes into a particle-driven gravity current --- a dimensionless framework transferable to dust disturbed by a landing plume or rover wheel, though every value here was measured in water at terrestrial gravity. Once deposited, dust instead competes with abrasion: MARSWIT tests on photovoltaic coverglass and cells \citep{gaier_effect_1991} showed occultation dominates below 50 m/s while abrasion dominates above 85 m/s (first visible at 89 m/s), with small particles depositing preferentially and large ones abrading more, though the resulting power loss stayed only a few percent at worst. Note that prior velocities correspond to a square galss test model 2.54 cm wide, and that scaling those values to Reynolds per meter would give speed of 1.27 and 2.16 m/s, respectively.

A sharper threat arrives at entry: impact erosion competes with the heat shield's ablative margin. Two thermal-protection studies found dust-impact erosion comparable in magnitude to thermochemical ablation under global-storm loading: for Schiaparelli, 2.1 mm (17\% of design thickness, 80\% of the ablation recession), dropping to 0.35 mm and 0.04 mm under regional-storm and quiescent dust \citep{palmer_modeling_2020} (particle-drag regime treated in Sec. 3.2); and for a rigid Mars 2020 capsule, 0.32-1.31 mm recession across a particle-size sensitivity study, likewise comparable to its \textasciitilde1.4-3 mm predicted ablation \citep{kroells_investigation_2025}. A third study reported 7 mm average erosion for a 200 kg/m2 aerobrake and a 29\% ablator mass penalty (1.3\% of vehicle mass), without comparing erosion to ablation magnitude \citep{papadopoulos_heatshield_1993} --- recession is controlled by particle-size distribution, not drag or heating model. The same wear mode fouls terrestrial cyclone hardware, cutting pressure drop up to 30\% at low loading --- plausibly relevant to a Mars ISRU separator, though Earth-specific \citep{yuu_reduction_1978}.

No single experiment has tested the fluid threshold, the impact threshold and the thermal-creep assist together, at true Martian density, gravity and CO2 composition; each study above varies only one or two factors and rescales the rest analytically. This matters because a structure's dust-abrasion and deposition budget is built today by chaining threshold numbers from different facilities and surrogate sediments, and the two-fold Greeley/Swann gap shows that chaining is not yet safe. Closing it needs a single low-pressure CO2 tunnel campaign, at Mars-representative density and grain size, measuring all three thresholds on the same bed in the same run.

\hypertarget{aerodynamics-in-the-low-density-and-rarefied-regime}{%
\section{Aerodynamics in the Low-Density and Rarefied Regime}\label{aerodynamics-in-the-low-density-and-rarefied-regime}}

\hypertarget{low-reynolds-number-aerodynamics-of-rigid-bodies}{%
\subsection{Low-Reynolds-Number Aerodynamics of Rigid Bodies}\label{low-reynolds-number-aerodynamics-of-rigid-bodies}}

A structure on the Martian surface meets the wind at a Reynolds number 35 to 40 times lower than the same structure on Earth, because the kinematic viscosity of the near-surface atmosphere is about \(5.7\times10^{-4}\) m²/s (CO\(_2\) at 800 Pa and 217 K, \(\rho=0.019\) kg/m³ \citep{lenoir_accommodation_2011}) against \(1.5\times10^{-5}\) m²/s for terrestrial air. A 1 cm strut or cable in a 10 m/s wind then has \(\mathrm{Re}\) of order \(10^2\) (on its diameter), a 1 m panel or lander \(2\times10^4\), and a 10 m habitat in a 30 m/s wind about \(5\times10^5\). Martian wind engineering therefore occupies \(\mathrm{Re}\approx10^2\)--\(10^6\), where its terrestrial counterpart works at \(10^4\)--\(10^8\), and it does so in incompressible flow: for \(U\lesssim30\) m/s, \(\mathrm{M}\lesssim0.13\) and the density variation stays below about 1\%. The aerodynamics of this range was developed for small aircraft \citep{lissaman_low-reynolds-number_1983, mueller_aerodynamics_2003}, and it is read here for its physics, not for its airfoils. Rotorcraft and airplanes, which combine chord Reynolds numbers \(\mathrm{Re}_c\) of \(10^3\)--\(10^4\) with tip Mach numbers up to about 0.9 \citep{koning_improved_2019, zhao_aerodynamic_2026}, are a compressible problem outside the scope of this review.

The physics is that of a boundary layer that stays laminar for most of the body. A laminar layer has little resistance to an adverse pressure gradient, so it separates early; transition then takes place in the separated shear layer, not on the wall, and the flow reattaches as a turbulent layer only if the Reynolds number is high enough, enclosing a laminar separation bubble (LSB). Lissaman \citep{lissaman_low-reynolds-number_1983} orders the regimes: below \(\mathrm{Re}_c\approx3\times10^4\) the layer is still laminar beyond the start of pressure recovery; near a critical \(\mathrm{Re}_c\approx7\times10^4\) reattachment sets in and performance changes by more than an order of magnitude; at \(10^5\) a long bubble covers 20--30\% of the chord; and only above about \(2\times10^5\) can transition be placed ahead of the adverse gradient. Mueller and DeLaurier \citep{mueller_aerodynamics_2003} put the loss of reattachment at \(5\times10^4\) and the bubble at 15--40\% of the surface. A rule quoted by Lissaman expresses reattachment as a Reynolds number of about \(5\times10^4\) based on the bubble length itself, which makes the mechanism a property of the separated shear layer rather than of any particular shape. One consequence matters for loads: forces depend on the state of the boundary layer and are therefore sensitive to anything that perturbs transition: trip strips 0.25\% of the chord high raised the maximum lift-to-drag ratio by 20\% at \(\mathrm{Re}_c\approx4\times10^4\) \citep{lissaman_low-reynolds-number_1983}.

The same sensitivity appears on the shapes a structure presents to the wind. A rigid flat plate in air at \(\mathrm{Re}=13{,}700\)--36,300 shows a lift-curve slope rising from 0.38 to 0.53 of the thin-airfoil value \(2\pi\) \citep{attar_experimental_2012}. On a blunt plate 2.5 mm thick at zero incidence, the leading-edge bubble reattaches at 22\% of the chord at \(\mathrm{Re}_c=3.2\times10^4\), with transition at 10\%, and at 21\% at \(3.4\times10^3\) with no transition detected at all \citep{anyoji_pressure-sensitive_2015}. A panel at incidence, the generic case of a solar array, thus sits in the range where lift and the position of reattachment move with \(\mathrm{Re}\).

For bluff bodies the question is where the flow separates. On sharp-edged bodies the edges fix separation and the flow becomes independent of \(\mathrm{Re}\) above a critical value, quoted by Greeley et al. \citep{greeley_wind_1974} as about \(1.1\times10^4\) for cubes and \(7.9\times10^4\) for a hemisphere-cylinder; a 1 m body at 10 m/s on Mars (\(2\times10^4\)) clears the first by less than a factor of 2 and lies below the second. On rounded bodies, such as domes, inflatable cylinders and masts, the separation point depends on whether the boundary layer is laminar or turbulent, and the pressure distribution changes abruptly across the critical range. The validation set of Ortega et al. \citep{ortega_efficient_2019} spans it: a tube at \(\mathrm{Re}_D\approx1.9\times10^4\), clearly subcritical; a sphere at \(4.2\times10^5\), just past the drag crisis; and cylinders at \(0.73\times10^6\)--\(8.27\times10^6\), supercritical, with pressure-coefficient differences of up to about 30\% in subcritical flow. Their inflatable hangar stands at \(\mathrm{Re}_D=47\times10^6\) on Earth; the same structure on Mars would fall to about \(10^6\), and a 10 m dome in a 10--30 m/s wind to \(2\times10^5\)--\(5\times10^5\), inside the critical range. Pressure coefficients taken from terrestrial practice for curved roofs, which assume supercritical flow, therefore do not transfer to curved Martian structures. Shedding stays organized at these Reynolds numbers: behind a hemisphere at \(\mathrm{Re}_D=5\times10^4\)--\(10^5\) Wood et al. \citep{wood_experimental_2018} identified von Kármán-type shedding at a Strouhal number \(\mathrm{St}=0.16\), arch-type shedding at 0.21--0.33 and shear-layer roll-up at 0.37--0.44. At lander scale, Lenoir et al. \citep{lenoir_accommodation_2011} computed the flow around a hemisphere and a half-cube of about 1 m at \(\mathrm{Re}\sim10^4\) under eight Martian boundary-layer profiles (friction velocity 0.95--2.74 m/s, roughness length 0.02--0.29 m), finding the mean velocity undistorted at 55° of elevation and Reynolds stresses stabilized beyond 1.8 m, without experimental validation.

The incoming flow is itself a low-Reynolds-number boundary layer, and its turbulence decides how much of the above applies. In CO\(_2\) at Martian pressure, Greeley et al. \citep{greeley_threshold_1980} found the wall layer laminar below a momentum-thickness Reynolds number of 425 and the ratio of friction velocity to free-stream speed constant at about 0.049 below 600; Merrison et al. \citep{merrison_environmental_2008} measured a ratio of turbulent to friction velocity of \(2.1\pm0.1\) over a flat plate at 900 Pa, comparable to terrestrial values. Computations made for Martian flight assume free-stream turbulence intensities of 0.082\% \citep{koning_improved_2019}, 0.16\% \citep{aprovitola_flows_2024} and 1\% \citep{zhao_flow_2026}, appropriate to quiescent air aloft, whereas an intensity of about 22\% is expected 2 m above the surface \citep{gunnlaugsson_telltale_2008}. Bubble behavior established in low-turbulence tunnels cannot be assumed for a structure immersed in the surface layer. Dust is a second route to transition: in simulations at flight conditions, suspended 50 μm particles triggered bypass transition and suppressed the LSB \citep{zhao_flow_2026}, and deposited dust acts as the roughness to which Lissaman's trip-strip result shows the regime is sensitive.

Prediction is the weak point. Lissaman finds no general quantitative method below \(\mathrm{Re}_c=3\times10^5\), and Mueller and DeLaurier find design codes reliable only down to \(2\times10^5\). The Martian computations confirm it at conditions that coincide with the surface problem. Aprovitola et al. \citep{aprovitola_flows_2024} ran steady two-dimensional RANS with the \(\gamma\)--\(\mathrm{Re}_\theta\) transition model at \(\mathrm{Re}_c=3.4\times10^4\) (chord 1 m) and \(\mathrm{M}=0.05\): separation was laminar, in several cases the model failed to recover turbulent kinetic energy and the layer never reattached, and results depended strongly on the imposed turbulence intensity. For a Martian vertical-axis wind turbine operating at \(\mathrm{Re}_c=5\times10^3\)--\(8\times10^4\), a fully turbulent model erred by 21\% in lift coefficient at 5° incidence against about 10\% with free transition, in a validation made only at \(\mathrm{Re}_c=1.6\times10^5\) in terrestrial air \citep{kumar_low_2010}. Two-dimensional RANS simulations give a maximum lift coefficient 12\% higher at \(\mathrm{Re}=10^5\) than at \(10^4\) \citep{moreschi_reynolds_2024}, and the \(k\)--\(\omega\) SST turbulence model follows measured trends only at low and moderate incidence \citep{daniello_assessment_2023}.

No force or pressure coefficient has been measured for a wind-engineering shape (a panel at incidence, a dome, a cylinder, a lattice member) at the Martian Reynolds number in an inflow with surface-layer turbulence and shear; the reviewed data are airfoils and plates in low-turbulence streams, or unvalidated computations. This matters because the drag coefficient sets both the load and the aerodynamic damping of a light structure, and the Strouhal number its shedding frequency, while curved shapes on Mars sit in or below the critical range that terrestrial coefficients avoid. Closing it does not need a Martian facility: the Martian full-scale Reynolds number equals that of a terrestrial model test, so the shapes can be tested in air at \(\mathrm{Re}=10^2\)--\(10^6\) with controlled turbulence intensity and surface roughness (Section 3.3).

\hypertarget{rarefied-and-transitional-flow-regimes}{%
\subsection{Rarefied and Transitional Flow Regimes}\label{rarefied-and-transitional-flow-regimes}}

The Knudsen number \(\mathrm{Kn}=\lambda/L\), with \(\lambda\) the molecular mean free path and \(L\) a stated length, decides where the continuum equations fail. Its regime boundaries are not standardized: slip flow begins at \(\mathrm{Kn}=10^{-3}\) for Shoja-Sani et al. \citep{shoja-sani_investigation_2014} and Kustova et al. \citep{kustova_experimental_nodate} and at 0.01 for Pekardan and Alexeenko \citep{pekardan_rarefaction_2018}, and ends at 0.1 or 0.25. What makes the question relevant on Mars is the size of \(\lambda\): White et al. \citep{white_aeolian_1997} give 6 μm at 1000 Pa and 293 K, and the surface band of 610--800 Pa at 210 K gives 7.6--9.8 μm (hard-sphere estimate \(\lambda=k_BT/(\sqrt2\,\pi d^2p)\) with a CO\(_2\) collision diameter \(d=3.3\times10^{-10}\) m), against 0.068 μm in terrestrial air. A mean free path a hundred times longer than on Earth does not make Martian wind a rarefied flow, but it moves the limit of the continuum from the sub-micrometer scale to the scale of thin edges, fibers and sensing elements.

Whether a surface structure is a continuum problem therefore depends on which of its lengths is asked about (Table~\ref{tbl:kn-elements}).

\begin{longtable}[]{@{}
  >{\raggedright\arraybackslash}p{(\columnwidth - 6\tabcolsep) * \real{0.56}}
  >{\raggedright\arraybackslash}p{(\columnwidth - 6\tabcolsep) * \real{0.14}}
  >{\raggedright\arraybackslash}p{(\columnwidth - 6\tabcolsep) * \real{0.15}}
  >{\raggedright\arraybackslash}p{(\columnwidth - 6\tabcolsep) * \real{0.15}}@{}}
\caption{Knudsen number on Mars of the elements of a surface structure, by characteristic length, and the corresponding flow regime.\label{tbl:kn-elements}}\tabularnewline
\toprule
Element & Length \(L\) & \(\mathrm{Kn}\) on Mars & Regime \\
\midrule
\endfirsthead
\toprule
Element & Length \(L\) & \(\mathrm{Kn}\) on Mars & Regime \\
\midrule
\endhead
habitat, lander or panel as a body & 1--10 m & \(10^{-6}\)--\(10^{-5}\) & continuum \\
\rowcolor{tablestripe}mast tube, strut or cable & 1--2.5 cm & \(4\times10^{-4}\)--\(10^{-3}\) & continuum \\
rigid panel seen edge-on; pore of a windscreen & 1--3 mm & 0.003--0.01 & onset of slip \\
\rowcolor{tablestripe}thinned panel or thick membrane & 100--300 μm & 0.03--0.1 & slip \\
membrane, by its thickness & 50 μm & 0.15--0.20 & transitional \\
\rowcolor{tablestripe}membrane edge radius; thin film & 20--25 μm & 0.3--0.5 & transitional \\
fine fiber, wire or sensing filament & 10 μm & about 1 & transitional \\
\rowcolor{tablestripe}dust grain & 1.56 μm & 3.73 & transitional \\
\bottomrule
\end{longtable}

The body rows of Table~\ref{tbl:kn-elements} explain why loads integrated over a structure can be computed with continuum methods: a 1 m body has \(\mathrm{Kn}\approx10^{-5}\), and at surface wind speeds (\(\mathrm{M}\lesssim0.13\)) compressibility does not change this. The remaining rows are what a blanket statement of continuum flow leaves out. The membranes tested as terrestrial models are 150--160 μm thick \citep{attar_experimental_2012, wood_experimental_2018}, which on Mars would give \(\mathrm{Kn}\approx0.05\)--0.06, and flight films are thinner: 20 μm Mylar in the modules of Chandra et al. \citep{chandra_modular_2018} gives 0.4--0.5, and a 50 μm membrane gives 0.15--0.20 on its thickness and 0.30--0.39 on a 25 μm edge radius. A rigid solar panel 1--3 mm thick presented edge-on is at the onset of slip, and thinning it to 100 μm takes it to 0.1. These are not small features of an otherwise continuum flow. On a thin body the edge is where separation is fixed, so the Knudsen number that matters for the shedding and the aerodynamic damping of a membrane or panel is that of the edge, not that of the body. The same edge on Earth has \(\mathrm{Kn}\) of order \(10^{-3}\).

For the body scale at low speed, the continuum assumption is supported by what little evidence exists. For a NACA 0012, Pekardan and Alexeenko \citep{pekardan_rarefaction_2018} found that no-slip Navier--Stokes over-predicts drag against a kinetic ES-BGK solution by 21\% at \(\mathrm{M}=0.8\) but by only 1\% at \(\mathrm{M}=0.15\), both at \(\mathrm{Kn}=1.19\times10^{-3}\): at surface Mach numbers the error at that Knudsen number is negligible. Their proposed limit for slip-corrected continuum solvers, \(\mathrm{M}/\sqrt{\mathrm{Re}}>0.01\), obtained in a gas other than CO\(_2\), would be exceeded at \(\mathrm{M}=0.04\)--0.13 only for \(\mathrm{Re}\) below about 16--170, that is, for elements of millimeter size or smaller, consistent with the table. Wall slip alone does not repair the continuum solution where it fails, because breakdown also occurs in separated regions and in the wake.

For the edge scale, the methods exist but the data do not. Shoja-Sani et al. \citep{shoja-sani_investigation_2014} showed that Navier--Stokes with first-order slip and temperature-jump walls reproduces direct simulation Monte Carlo (DSMC) throughout the slip regime (\(\mathrm{Kn}\leq0.1\), on chord) and deviates in surface pressure and drag once the local gradient-length Knudsen number exceeds 0.05, but at \(\mathrm{M}=0.8\) and 2 and in air. At the other end, Shapiro and Manela \citep{shapiro_thin-airfoil_2024} showed that a free-molecular solution for a thin plate agrees with DSMC down to chord-based \(\mathrm{Kn}\) of order one for a monatomic gas at \(\mathrm{M}\lesssim0.5\), without experimental check. The Martian edge, at \(\mathrm{Kn}=0.1\)--0.4 and \(\mathrm{M}\approx0.05\), lies between the two, in a transitional regime for which no drag coefficient, Strouhal number or damping has been computed or measured. No reviewed source bounds the size of the rarefaction effect on these quantities.

Instrumentation and grains live in the same rows of the table. Wind sensors and telltales rely on fibers, films and filaments whose size can be comparable to \(\lambda\), so a drag law or calibration obtained at 1 bar does not transfer, and the practice is to absorb rarefaction empirically by calibrating at Martian pressure: the Phoenix Telltale, a 10 mg Kapton cylinder hung on Kevlar fibers, was calibrated in a low-pressure wind tunnel, at 1400 Pa of air in the case shown, and extrapolated to Mars by model \citep{gunnlaugsson_telltale_2008}. The pores of about 1 mm assumed for a porous infrasound windscreen \citep{pitre_porous_2019} sit at the onset of slip. For dust, White et al. \citep{white_aeolian_1997} report a particle Knudsen number of 3.73 for 1.56 μm grains, and rarefaction acts inside the bed as well: Küpper and Wurm \citep{kupper_thermal_2015} find that insolation-driven thermal creep, a rarefied-gas flow through the pores, lowers the entrainment friction velocity by 4--19\% at 717 W/m², from an air tunnel at 320--930 Pa whose data cannot separate Newtonian from Cunningham slip-corrected drag on grains of roughly 30--60 μm; a microgravity experiment gave an order-of-magnitude scaling only \citep{kuepper_amplification_2016}.

The rarefied toolbox itself was built for the opposite corner of the map, high speed at altitude, and transfers as method only. Bird's hard-sphere DSMC \citep{bird_structure_1969} placed the change of flow structure between \(\mathrm{Kn}=1\) and 0.1 for hypersonic flow past cylinders and spheres; bridging formulas interpolate between the continuum and free-molecular limits from hypersonic data in terrestrial air, with lift-to-drag errors up to 20.9\% \citep{potter_rarefied_1992}; a learned surrogate reproduces free-molecular DSMC pressures about \(5\times10^4\) times faster than DSMC \citep{huang_efficient_2025}; and the one validation in Martian gas is the Viking 1 entry, continuum below about 70 km and transitional above \citep{blanchard_aerodynamic_1997}, where shock-layer dust is itself transitional \citep{papadopoulos_heatshield_1993, palmer_modeling_2020}. Ground-test similarity requires matching \(\mathrm{Kn}\), \(\mathrm{M}\) and the wall-to-free-stream temperature ratio \citep{kustova_experimental_nodate}, which no rarefied facility in the reviewed sources does at \(\mathrm{M}<0.8\). Cost shapes the choice of method: DSMC needs cells smaller than \(\lambda\) and was too expensive at \(\mathrm{Re}_c\geq10^3\) for Pekardan and Alexeenko, for whom a kinetic ES-BGK solver proved most efficient.

No rarefied or slip-corrected aerodynamics has been validated in CO\(_2\) at low speed. The window is only bracketed: slip-corrected Navier--Stokes was checked against DSMC only at \(\mathrm{M}\geq0.8\) \citep{shoja-sani_investigation_2014}; \(\mathrm{M}=0.15\) was examined only at \(\mathrm{Kn}=1.19\times10^{-3}\) \citep{pekardan_rarefaction_2018}; free-molecular theory holds down to \(\mathrm{Kn}\approx1\) for a monatomic gas, without experimental check \citep{shapiro_thin-airfoil_2024}; and the one milli-newton balance reviewed was built for a hypersonic N\(_2\) tunnel, with linearity error above 10\% below 0.1 mN \citep{wu_design_2021}. This matters because the edges of membranes and thinned panels, and the sensing elements of instruments, lie in that window, where no drag, shedding or damping data exist and where the continuum premise used for the body does not hold. Closing it requires DSMC or kinetic simulation of CO\(_2\) flow past a thin edge and an edge-on plate at \(\mathrm{M}\lesssim0.1\) and \(\mathrm{Kn}\) from \(10^{-2}\) to 1, checked against slip-corrected Navier--Stokes, then force measurements with a dynamically calibrated balance in low-density CO\(_2\).

\hypertarget{simulation-and-experimental-validation-methods}{%
\subsection{Simulation and Experimental Validation Methods}\label{simulation-and-experimental-validation-methods}}

Validating a wind load on a Martian surface structure means reproducing a specific set of conditions: the Reynolds number at the scale of the structure (\(10^2\)--\(10^6\), Section 3.1); an incoming boundary layer with the shear and turbulence of the surface layer; for flexible structures, the density ratio and the aerodynamic Cauchy number (Sections 5.1 and 5.2); and, where thin edges control separation, their Knudsen number (Section 3.2). The Mach number is not among them. Facilities and codes built for entry and high-speed flight, such as rarefied tunnels at \(\mathrm{M}=0.8\)--7.0 \citep{kustova_experimental_nodate}, supersonic retropropulsion tests \citep{edquist_computational_2021}, arc-jet particle-erosion experiments \citep{palmer_simulation_nodate} and force balances for hypersonic streams \citep{wu_design_2021}, match groups that do not govern surface wind and are outside the scope of this review. What remains falls into four routes, each of which reproduces part of the set.

The first route is the conventional wind tunnel in air, and its relevance is easy to overlook. Because the Martian Reynolds number is 35--40 times lower than the terrestrial one, the full-scale Martian value coincides with that of an ordinary model test. Takadate and Uematsu \citep{takadate_steady_2019} characterized the steady and motion-induced forces on long-span membrane roofs by large-eddy simulation at 1/400 scale and \(\mathrm{Re}\approx2\times10^4\), in smooth flow and in a simulated boundary layer with a turbulence intensity of 0.21, and obtained aerodynamic stiffness and damping in good agreement with experiment. Wood et al. \citep{wood_experimental_2018} measured the flow and the deformation of an inflated hemisphere at \(\mathrm{Re}_D=5\times10^4\)--\(10^5\) in a turbulent boundary layer, though without synchronizing the two. Ortega et al. \citep{ortega_efficient_2019} validated their method against tunnel data for a four-tube shelter at \(\mathrm{Re}_D=1.71\times10^5\), with one configuration at \(1.9\times10^4\). Greeley et al. \citep{greeley_wind_1974} relied on Reynolds independence above critical values to study flow over sharp-edged models in an open-circuit tunnel. Rigid-body force and pressure coefficients at Martian Reynolds numbers can therefore be measured on Earth today, with the inflow turbulence under control. What such a test does not reproduce is the fluid: the density ratio and added mass are terrestrial (Sections 5.1 and 5.2), and so is the edge Knudsen number. For rigid shapes that is acceptable; for light flexible structures it is not.

The second route lowers the pressure. The Mars Wind Tunnel of Tohoku University, an ejector-driven facility built for Mars-airplane aerodynamics, reaches \(\mathrm{Re}=10^4\)--\(10^5\) on a 50 mm chord at 1 kPa total pressure \citep{anyoji_development_2009}. For surface structures its interest lies in low Reynolds number at low density on a small rigid model, not in its Mach range. The limits are those of the design: the gas is air near 288 K, not cold CO\(_2\); runs last about 1 s; and the wall inclination tuned for 1 kPa leaves an axial pressure gradient ten times larger at 10 kPa (0.22 against 0.023 Pa/mm). Pressure-sensitive paint resolved surface pressure there down to 1 kPa, with a sensitivity that decayed by 34\% in 7 days and required in situ calibration \citep{anyoji_pressure-sensitive_2015}. D'Aniello \citep{daniello_assessment_2023} compared a RANS solver with published data from this tunnel at \(\mathrm{Re}=1.0\times10^4\)--\(2.3\times10^4\), without stating the reference length and for a single geometry.

The third route reproduces the Martian gas, and its facilities differ mainly in scale. The smallest, the AWTS of Merrison et al. \citep{merrison_environmental_2008}, is a recirculating wind tunnel 0.4 m in diameter and 1.5 m long inside a cryogenically cooled chamber, holding 600--1000 Pa of CO\(_2\) at speeds up to 40 m/s. Its inlet turbulence is about 16\%, or 4\% with a double mesh, and its wall layer has been characterized (friction velocity \(0.69\pm0.03\) m/s at 8.4 m/s and 900 Pa). Density, viscosity and mean free path are Martian there, and so are the density ratio and the edge Knudsen number, which makes it a natural place to calibrate instruments and to study entrainment: dust lifted at \(20\pm2\) m/s at 930 Pa, whereas sand did not move below 40 m/s at 900 Pa. The Phoenix Telltale was calibrated in a low-pressure tunnel of this kind \citep{gunnlaugsson_telltale_2008}. At particle scale no tunnel is needed at all: a plain pressure chamber with time-resolved particle image velocimetry resolved the settling of more than 10,000 dust-sized spheres at 13.2--218.6 mbar and can be filled with a Martian gas mixture \citep{alvarez_direct_2024}. A tunnel 0.4 m across, however, cannot hold a structure or a lander.

Two facilities go beyond the scale of grains and sensors. MARSWIT is a 13 m open-circuit boundary-layer tunnel with a 1.2 by 0.9 m test section inside a 4000 m³ chamber, operable from about 1 bar to about 5 mbar and reaching 100 m/s at that pressure \citep{merrison_environmental_2008, alvarez_ripples_2025}. Operated with 95\% CO\(_2\), it gave a threshold friction velocity of 2.2 m/s for 210 μm particles at 5 mbar, against 0.22 m/s in terrestrial air \citep{greeley_threshold_1980}. It offers a developed boundary layer at Martian density, but it cannot be cooled. AWTS-II is a recirculating tunnel in a climatic chamber 2.1 m in diameter and 10 m long, with control of pressure (0.1--1000 hPa), gas composition, surface temperature (down to about 100 K) and dust \citep{holstein-rathlou_environmental_2014}. Its limits are those of a recirculating design: the maximum speed falls with pressure, to about 18 m/s near 10 hPa; the speed varies by up to 40\% across the section, and the flow veers by up to 25° at the lowest pressures and speeds; the boundary layer over the test-section floor, about 15 cm thick, is not controlled; and neither is the air temperature, the bulk gas being difficult to cool below 0 °C even with the plates at cryogenic temperature. Its turbulence, 10--20\% without meshes and about 5\% with a double mesh, brackets the intensity expected near the Martian surface (Section 3.1). Either facility could hold a sub-meter model at Martian density. Neither reproduces Martian gravity, and in none of the three can Reynolds similarity be kept at tunnel scale and grain scale at once.

The fourth route is numerical, and its validation is terrestrial throughout. Transition-sensitive RANS has been validated mostly on terrestrial airfoils, as in the work of Aprovitola et al.~on an Eppler 387 at \(\mathrm{Re}_c=6.0\times10^4\), rather than on a potential Martian wing \citep{aprovitola_flows_2024}, and at \(\mathrm{Re}_c=1.6\times10^5\) for a Martian wind turbine operating at \(5\times10^3\)--\(8\times10^4\) \citep{kumar_low_2010}. The Reynolds-stress computation of flow around a lander under Martian boundary-layer profiles has no experimental counterpart \citep{lenoir_accommodation_2011}, and the direct simulation of a vertical-axis turbine at \(\mathrm{Re}_c=4500\) reports no validation \citep{dunn_vortex_nodate}. Low-cost aeroelastic methods carry their terrestrial calibration with them. The potential-flow method of Ortega et al. \citep{ortega_efficient_2019}, with separation predicted by Stratford's criterion, performs best at \(\mathrm{Re}_D=10^6\)--\(10^7\) and shows pressure-coefficient differences up to about 30\% in subcritical flow, the regime towards which Martian density pushes the same structure. The kite model of Cayon et al. \citep{cayon_fast_2023} cannot predict stall. For thin edges, the free-molecular solution of Shapiro and Manela \citep{shapiro_thin-airfoil_2024} was compared only with the authors' own DSMC, for a monatomic gas, and remains untested experimentally. Caiazzo et al. \citep{caiazzo_structures_2026} conclude that no validation data exist for pressurized habitats on lunar or Martian surfaces.

Each route thus reproduces one part of the Martian condition: Reynolds number and inflow turbulence in terrestrial air; Reynolds number at low density on a 50 mm rigid model for one second; the Martian gas and state at 0.4 m; and numerical models calibrated on terrestrial data. No reviewed facility combines Martian density and temperature, a controlled boundary-layer inflow and a model at structure scale, and no reviewed code has been validated against a measurement at Martian density. This matters unequally. For rigid bodies the first route is sufficient and simply has not been used: no coefficient of a wind-engineering shape has been measured at Martian Reynolds number (Section 3.1). For light flexible structures the missing conjunction is what sets the damping and the response (Sections 4.2 and 5.1--5.3), and no route available today reproduces it. Closing the gap therefore needs, in order: Reynolds-matched tests of the relevant shapes in conventional boundary-layer tunnels; CO\(_2\) and cold operation of the low-pressure tunnel, which its authors name as their next step \citep{anyoji_development_2009}, for low-density checks on small models; a Martian-state chamber larger than 0.4 m only for the flexible cases that remain; and a standardized test procedure for flexible structures, the shortfall Caiazzo et al. \citep{caiazzo_structures_2026} identify for habitats.

\hypertarget{structural-systems-for-the-martian-surface}{%
\section{Structural Systems for the Martian Surface}\label{structural-systems-for-the-martian-surface}}

\hypertarget{rigid-structures-habitats-and-isru-facilities}{%
\subsection{Rigid Structures: Habitats and ISRU Facilities}\label{rigid-structures-habitats-and-isru-facilities}}

On Mars the load that governs a pressurized shell is the pressure difference across it, not the wind. Noor et al. \citep{noor_structures_2000} treat inflatable habitats as pressure vessels, with external pressure below 1\% of the internal value on Mars; the same logic applies to a rigid shell. Caiazzo et al. \citep{caiazzo_structures_2026} give a surface pressure of 0.6 kPa against an optimum internal pressure of 101 kPa (a lunar-context figure) and conclude that pressurization, not gravity, dominates the load. Benaroya et al. \citep{benaroya_engineering_2002}, reviewing lunar base concepts, found that the weight of the regolith shielding cover balances only 10--20\% of a pressurization of about 103 kPa at 1.62 m/s², and that radiation protection alone requires at least 2.5 m of cover. The Moon has no atmosphere, so wind and dust loads are absent from that framework and must be added for Mars, where gravity of 3.72 m/s² also raises the balanced fraction by an amount no reviewed source quantifies.

Design studies for Mars accordingly shape the shell to carry pressure in compression. Soureshjani et al. \citep{soureshjani_sustainable_2023} generated seven in situ concrete forms from optimum parabolic arches and analyzed them in Abaqus under self-weight plus 1 atm (101,325 Pa) interior pressure, keeping the maximum principal stress below the 3.92 MPa tensile limit of simulated sulfur concrete (\(E\) = 6.5 GPa). The best simple form, MarZ-5, needs 221.01 m³ of concrete; algorithmic shape optimization (MarZ-7) required 14.59\% more and gained nothing. The model carries no wind, dust, seismic or impact load, assumes rigid supports, and is checked for constructability only by a 1:200 print. Soureshjani and Massumi \citep{soureshjani_martian_2022} had earlier quantified those loads: a design wind of 25.9 m/s, the Viking 1 maximum over 350 sols, at 0.016 times terrestrial density gives a dynamic pressure \(q\) of 6.70 Pa, about 0.04\% of the structure's weight, and they class marsquake and impact loads as negligible too.

Amini et al. \citep{amini_space-technological_2023} designed clusters of ten hexagonal habitat units for 4--9 crew, each in a 73.96 × 51.7 m envelope of 14--24 m height, adjustable to wind and dust storms, with a double-layer pressure vessel (interspace at 80\% of 1 atm) and robotic regolith printing; exterior CFD and wind-tunnel verification were deferred to later papers. Janabadi et al. \citep{janabadi_structural_2025} then treated the wind. Their URANS \(k\)--\(\omega\) SST simulation of a dust-storm worst case (CO2 at 205 K, \(\rho\) = 0.020 kg/m³, \(U\) = 30 m/s at \(z\) = 40 m, 10 s of flow) gives a wind pressure of 5.42 Pa and 293 N of pressure drag on the whole unit, 74 N on the anti-dust-settling membrane, against a 100.3 kPa interior--exterior pressure difference. Their finite-element optimization of sintered basalt (\(E\) = 73 GPa, tensile strength 14 MPa) cut peak utilization from 1432\% (linear elements) and 902\% (shells) to 88\% and 92\%, with a total displacement of 0.02 cm. The source's stage-wise reduction percentages exceed 100\% in places, however, and its final peak tensile stress (17 MPa) exceeds the strength adopted, so that end point is uncertain.

The two wind estimates differ by under 25\% (5.42 and 6.70 Pa) and lie four orders of magnitude below the pressure load. Rossi et al. \citep{rossi_computational_2024} applied 630 Pa at Mawrth Vallis to the regolith shield of an inflatable habitat, two orders higher. At 0.020 kg/m³ that would need about 250 m/s, roughly the sound speed, so the figures are not comparable; the shield displaced only \(4\times10^{-5}\) m. Negligibility is thus robust to the load estimates: a factor-two spread in modeled near-surface speed multiplies \(q\) by four, still under 0.03\% of the pressure load, and even 630 Pa is 0.6\%. The wind input is weaker: the 25.9 m/s design speed is a lander record, not a return-period value, and the structural analyses are static or quasi-static, with no reported natural frequency or gust response.

Wood et al. \citep{wood_experimental_2018} measured shedding behind an inflatable hemisphere (\(D\) = 0.150 m) in a turbulent boundary layer at \(\mathrm{Re}_D\) = \(5\times10^4\)--\(10^5\), in air at 1.225 kg/m³ and 5.14--10.24 m/s. Coherent frequencies provided Strouhal values of \(\mathrm{St}\) = 0.16 (von Kármán), 0.21--0.33 (arch-type) and 0.37--0.44 (shear-layer roll-up), the last approaching the 30--120 Hz natural frequencies of their flexible membrane. \(\mathrm{St}\) is geometric and should transfer, but speed and pressure do not: equal \(\mathrm{Re}\) at fixed \(D\) and viscosity in air about 60 times thinner demands about 60 times the speed. For an illustrative 10 m shell at 30 m/s, that \(\mathrm{St}\) would put shedding near 0.5--1.3 Hz, which suggests, without demonstrating, that resonance is unlikely for a stiff shell; checking it would need natural frequencies and habitat-scale \(\mathrm{Re}\), neither reported. The anti-dust-settling membrane, drawing a quarter of the drag, is the kind of light element for which negligibility cannot be assumed.

Resistance is a larger uncertainty than the wind load. Wu et al. \citep{wu_comprehensive_2024} compared seven space-concrete families and recommended geopolymer, with sulfur concrete second for non-equatorial lunar sites. They report compressive strengths of 32--50 MPa for sulfur concrete, 32.2 MPa for a 3D-printed Martian-soil geopolymer with basalt fibers and above 100 MPa for a lunar-simulant geopolymer, but also sublimation of sulfur concrete in vacuum at about 1 cm per 4--6 years. Much of this comes from lunar simulants and vacuum, so the sublimation rate cannot be assumed to hold under 0.6 kPa of CO2 \citep{caiazzo_structures_2026}, and the review offers almost no design loads and no validation in the Martian environment. Janabadi et al. \citep{janabadi_structural_2025} adopt \(E\) = 73 GPa and a tensile strength of 14 MPa, Soureshjani et al. \citep{soureshjani_sustainable_2023} 6.5 GPa and 3.92 MPa, both from simulants and literature, since no Martian regolith sample has been returned. Prefabricated modules have been sized at 7.5 m \citep{cohen_first_2015} and 13.7 m \citep{bell_mars_2005} in diameter, the latter matching a heavy launcher's payload diameter, whereas the 74 m envelope of Amini et al. \citep{amini_space-technological_2023} is built in situ from printed regolith, whose interlayer behavior remains partly unknown \citep{janabadi_structural_2025}.

\hypertarget{lightweight-membrane-and-deployable-systems}{%
\subsection{Lightweight, Membrane, and Deployable Systems}\label{lightweight-membrane-and-deployable-systems}}

Section 4.1 concluded that wind is negligible for a pressurized shell because wind pressures of 5--7 Pa, such as the 5.42 Pa of Janabadi et al. \citep{janabadi_structural_2025}, lie four orders of magnitude below a pressure load of about 100 kPa. That holds only while internal pressure supplies the stiffness. Inflatable, membrane, and deployable systems have a low stiffness-to-mass ratio precisely where it does not: packed, deploying, partially inflated, or as an unpressurized skin. The evidence on those states comes from vacuum, orbit, or dense terrestrial air, none from Mars, so their wind sensitivity is at present an inference from mechanism, not a measured result.

Where the shell is fully pressurized, lightweight and rigid designs agree: Noor et al. \citep{noor_structures_2000}, Rossi et al. \citep{rossi_computational_2024}, and Caiazzo et al. \citep{caiazzo_structures_2026} all take the interior--exterior pressure difference as the governing membrane load. Outside the pressurized state stiffness is far lower. Schenk et al. \citep{schenk_review_2014}, reviewing packing and rigidization of inflatable booms, note that large structures may need only a few pascals of inflation pressure, against \(10^5\) Pa or more for small strain-rigidized booms, report that residual creases can cut the effective membrane modulus by up to two orders of magnitude at low stress, and conclude that z-folding, as flown on the 28 m booms of the Inflatable Antenna Experiment, deploys unstably. A few pascals is the order of the Martian wind pressures above, yet the evidence is orbital: vacuum and microgravity, not 3.72 m/s² and 0.6 kPa of CO₂ with wind. Passive schemes sit lower still. The Self-inflating Adaptive Membrane of Sinn et al. \citep{sinn_design_2012} relies on trapped air expanding against vacuum with an assumed 100 Pa difference, a trapped mass that could not be measured, and had not flown; Chandra et al. \citep{chandra_modular_2018} pressurize 20 µm Mylar modules with sublimate powders at 0.1--1 Pa. Against a Martian ambient of about 0.6 kPa neither could inflate as sized, and 0.1--1 Pa is far below the roughly 9 Pa dynamic pressure of 30 m/s at 0.020 kg/m³. Chandra et al.'s beam-theory result that a one-dimensional module assembly out-stiffens a single inflatable holds for a 1 N steady tip load and was not tested. Stiffness can be geometric instead: an origami-inspired metamaterial \citep{noauthor_origami-inspired_nodate} carried 2700 N, over 1600 times its 0.16 kg weight, in quasi-static compression, but at centimeter scale, at 1 g, actuated by hand and never tested in vibration.

Once the structure is flexible, the load depends on its deformation. For a given structure the mass ratio \(\mu^*\) is about 60 times higher at Martian density, which may weaken coupling, but no reviewed source measures that range. Pappa et al. \citep{pappa_structural_2003}, summarizing nine NASA campaigns, report that membranes vibrating in air have lower natural frequencies and higher damping than in vacuum; Mars lies between the two, so such data bracket the response without fixing it.

Not every light element is at risk. Pitre and Petculescu \citep{pitre_porous_2019} estimated that the lift-to-weight ratio of a 1 m porous dome is about two orders of magnitude lower on Mars than on Earth, so simple anchoring suffices, excluding flow separation, flapping, and clogging. Janabadi et al. \citep{janabadi_structural_2025} found 74 N of the 293 N pressure drag on the anti-dust-settling membrane, a quarter of the total, without reporting membrane motion. System-level evidence is missing: Caiazzo et al. \citep{caiazzo_structures_2026} conclude that flexible-habitat experience is confined to orbit with no validated surface data, Rossi et al. \citep{rossi_computational_2024} applied wind (630 Pa) only to the regolith shield of their inflatable habitat. Paech \citep{paech_structural_2016} and Cai et al. \citep{cai_earth_2026} add only terrestrial membrane practice and hotel-derived morphology priors.

No source measures the wind response of a creased, partially inflated, or unpressurized membrane at Martian density. It matters because in those states gas-supplied stiffness \citep{schenk_review_2014, chandra_modular_2018} may be of the same order as the 5--9 Pa wind pressure \citep{janabadi_structural_2025}, so the negligibility argument of Section 4.1 cannot be carried over. Closing it needs deployment and load tests of creased membranes in a CO₂ chamber near 0.6 kPa with imposed flow, recording deformation and modal frequency, to feed the coupled-solver work of Sections 5.1--5.3.

\hypertarget{fluid-structure-interaction}{%
\section{Fluid-Structure Interaction}\label{fluid-structure-interaction}}

\hypertarget{aeroelasticity-of-flexible-structures-the-terrestrial-baseline}{%
\subsection{Aeroelasticity of Flexible Structures: The Terrestrial Baseline}\label{aeroelasticity-of-flexible-structures-the-terrestrial-baseline}}

Wind-tunnel work on light membranes in terrestrial air agrees on how the response grows and on the route to instability, but not on the wind speed at which instability sets in, and every such speed was measured in air of 1.2 kg/m³ or denser. Wu et al. \citep{wu_aeroelastic_2023} tested 1:100 models of air-supported structures: latex and polyurethane membranes 0.6 m wide, held up by an internal overpressure of 50--200 Pa and exposed to wind speeds \(U\) of 5--13 m/s. The Reynolds number, based on the model width, was 2.0--5.2\(\times10^5\), with \(\mathrm{Re}\) similarity relaxed 200-fold. Displacements, both mean and fluctuating, grew when the internal pressure or the membrane stiffness fell and when the wind speed or its turbulence rose. Two ratios organized these trends well. One compares the internal pressure with \(\rho U^2\), the pressure the wind can exert, where \(\rho\) is the air density. The other, of the Cauchy type, compares the stiffness of the membrane, taken per unit width as its elastic modulus times its thickness, with that same wind pressure acting over the model width. Only the most flexible model, a latex membrane of stiffness 468 N/m, became unstable. It did so above about 9 m/s in the low-turbulence empty tunnel, when vortex shedding locked onto the membrane's second vibration mode. The cases closest to similarity with the full-scale structure buffeted instead, shaken by the turbulence without settling on a mode.

The same route to instability recurs in other shapes, and it has a recognizable signature. Behind a bluff body, vortices are shed at a frequency that rises with wind speed. When that frequency approaches a natural frequency of a flexible structure, the structure's own motion can take over the shedding and hold it at the structure's frequency over a range of speeds. This is vortex-induced lock-in, and in tunnel tests it shows up as a jump in vibration amplitude, a change of the dominant mode and a fall of the damping toward zero. The studies place it on a dimensionless axis, the reduced velocity \(U/(fL)\), defined as the wind speed \(U\) divided by the product of a natural frequency \(f\) of the structure and its span \(L\), or the number of spans the air travels during one cycle of vibration. Turbulence is usually quoted as the turbulence intensity \(TI\), the standard deviation of the wind speed as a fraction of its mean.

Wu et al. \citep{wu_research_2015} tested closed saddle-shaped latex membranes of 0.6 m span and pretensions of 10 and 40 N/m, in a low-turbulence flow (\(TI\) = 0.5\%). At the wind directions where one mode was excited, its amplitude reached 2--4 times the value at other directions, the damping fell almost to zero, and shedding locked onto the mode at reduced velocities of 0.8--1.0. Because the damping approached zero but never turned negative, they read the event as vortex-induced resonance and not as classical flutter, in which the motion draws energy from the flow and the damping would become negative. Chen et al. \citep{chen_experimental_2022} exposed a 1:100 latex spherical membrane, 0.6 m in span and inflated to 200 Pa, to increasing wind speeds. At a critical speed of 7.5 m/s the dominant mode jumped from a horizontal pair at 2.4 Hz to the third mode at 9.1 Hz and the damping dropped to near zero; with that third-mode frequency, the reduced velocity is 1.37.

Two recent studies used ETFE (ethylene tetrafluoroethylene) foil, a material common in lightweight roofs. Li et al. \citep{li_flow_2025} tested a 1:15 hexagonal roof with \(TI\) of at most 1.0\% and no Reynolds-number similarity; at 20° incidence the root-mean-square (RMS) displacement rose by 220\% as the reduced velocity went from 1.30 to 1.95. Qin et al. \citep{qin_fluidstructure_2026} followed the approach to lock-in step by step on a closed 1:10 saddle enclosing a trapped air cavity. As the wind rose from 5 to 20 m/s, the shedding frequency climbed from 9.84 to 30.24 Hz and the first structural frequency from 5.40 to 27.92 Hz, so the gap between them narrowed from a factor of 1.8 to 1.08, while the aerodynamic damping, the share contributed by the airflow, fell from 3.43\% to 0.37\%. Instability itself was extrapolated from this trend, not observed. The Reynolds number of this test, 1.38--5.52\(\times10^5\), cannot be compared with the others, because the length on which it is built was not declared.

The critical reduced velocity thus runs from 0.8--1.0 through 1.37 to 1.95: a window, not a constant. Forced-vibration LES of long-span roofs points to the same window: Takadate and Uematsu \citep{takadate_steady_2019} found destabilizing aerodynamic damping beyond \(U/(fL)\) of about 1.0--2.0, a limit they call unclear, and Yang et al. \citep{yang_nonlinear_2021} found it negative at low reduced frequency and nonlinear in amplitude. Whether lock-in occurs at prototype scale remains open. Chen et al.~report mass and stiffness scales of 1:10.6 and 1:3.5 against a target of 1:100, and span-based \(\mathrm{Re}\) two orders below the prototype (\(4.5\times10^5\) against \(4.5\times10^7\)); Wu et al. \citep{wu_research_2015} also relaxed mass and elastic scales, so their model responds more than a prototype would; and Wu et al. \citep{wu_aeroelastic_2023} conclude that prototype-scale structures tend to buffet. Turbulence adds a discrepancy. Li et al. \citep{li_aeroelastic_2022}, on a 0.7 × 0.9 m PVC hypar, found that moving from normal to typhoon wind (\(TI\) = 14\% to 20.7\%) cut mean and fluctuating deformation by 11.73--62.50\% yet raised suction deformation by up to 16.33\%; damping doubled at 11 m/s but fell below the normal-wind value at 15--19 m/s. Wu et al. \citep{wu_aeroelastic_2023} find the opposite sign for mean response, in a different structure.

The tools rest on hypotheses that exclude shedding. No reviewed source examines coalescence flutter and tunnel lock-in on one structure. Idealization also moves the answer: Scott et al. \citep{scott_aeroelastic_2007} found dynamic methods disagreeing where static ones agreed. Coupled membrane type roof and hangar solvers were checked against rigid-model pressures \citep{he_wind_2017}, low-order simulations \citep{flores_efficient_2019}, coupled fluid-structure interaction solvers \citep{alsofi_evaluation_nodate}, or gust impacting simulations \citep{de_nayer_fluidstructure_2024}. Yet coupling matters: He and Shen \citep{he_wind_2017} obtained divergence of a 2.9 m-radius gas holder at 34 m/s only with fluid--structure interaction. Inflatable aeroshells are the exception, checked in a tunnel at \(\mathrm{M}\) = 0.3 (\(D\) = 0.08 m) but only after fitting a modulus: Saha et al. \citep{saha_fluid-structure_2023} needed 700 MPa for a 51 Hz roll forced by wake shedding, Fujita et al. \citep{fujita_fluidstructure_2025} 500 MPa for 42.5 Hz. With membrane densities of 2640 and 900 kg/m³, that 40\% spread suggests the calibration absorbs modeling choices.

Flexible lifting surfaces at Martian-flight Reynolds numbers are scarcer, and related to flight conditions. Simpson et al. \citep{simpson_aeroelastic_2007} tested an inflatable wing (chord 0.33 m, \(\mathrm{Re}_c\) = 3--6\(\times10^4\), \(q\) = 100--400 Pa) at its 41.4 kPa design pressure: tip deflection was 0.19 cm at flight conditions and 2.57 cm at 16° and 400 Pa, with wash-in bending--torsion coupling; at a third of design pressure and high incidence and \(q\) the root buckled, outside the flight envelope. Attar et al. \citep{attar_experimental_2012} measured latex membrane wings at \(\mathrm{Re}\) = 13,700--36,300 (chord 0.102 m), where flexible models showed far larger RMS lift and drag than a rigid plate at the highest \(\mathrm{Re}\); flutter or limit-cycle oscillation has been proposed as the cause, with computed flutter at \(\mathrm{Re}\) = 19,720--37,400 for 5--10\% prestrain, but that model excludes separation and no deformation was measured.

None of this transfers as a magnitude. What survives is the dimensionless mechanism, lock-in near \(U/(fL)\) of 1--2 with collapsing damping. What does not is density: for the same structure and speed, atmosphere density values of \(\rho\) = 0.020 kg/m³ make Cauchy fluid number, \(\mathrm{Ca}_f=\rho U^2/E\), about 60 times smaller, and \(\mu^*\) about 60 times larger (\(\mathrm{Ca}_s\), built with the density of the solid, is unchanged). Alsofi and Chner \citep{alsofi_evaluation_nodate} found added mass of 8.56 kg/m² on a 10 × 20 m membrane of 2 kg/m², about four times its own mass; were their coefficient to hold, it would fall to about 0.14 kg/m² on Mars, so the strongly coupled regime of terrestrial membranes may not exist there. Matching \(\mathrm{Re}\) would push \(\mathrm{M}\) toward 1 (\(a\) ≈ 240 m/s), beyond the incompressible roof solvers. No test settles whether lock-in exists at prototype similarity, and that decides whether the 0.8--1.95 window means anything for design. Closing it needs an undistorted, turbulent-inflow test with measured added mass and damping against speed, repeated with \(\mu^*\) and \(\mathrm{Ca}_f\) varied separately, in air first and at low density afterwards (Section 5.3).

\hypertarget{dynamic-response-and-large-deformation}{%
\subsection{Dynamic Response and Large Deformation}\label{dynamic-response-and-large-deformation}}

Gust loading exposes what static estimates omit. Based on Earth atmosphere results, De Nayer et al. \citep{de_nayer_fsi_2022} coupled large-eddy simulation (LES) to a finite-element solver for an air-inflated silicone hemisphere in a turbulent boundary layer at \(\mathrm{Re}\) = 10\(^5\) (hemisphere diameter \(D\)) and found that a gust of amplitude 1.5 times the free-stream speed doubled the global forces, with an apex principal strain of 6.5\% beyond the 5\% validity limit of the material model used. The same group \citep{de_nayer_fluidstructure_2024} imposed a 10-to-25 m/s gust on a full-scale 6 × 6 m hyperbolic paraboloid at \(\mathrm{Re}_L\) ≈ 4×10\(^6\) (\(L\) = 6 m): vertical deflection reached 9 mm against 3.9 mm quasi-steady and stresses stayed within +5\% and −6\% of the 4 kN/m pretension, with \(U/(f_1L)\) = 0.12 at \(f_1\) = 14.25 Hz, an order of magnitude below the 0.8--1.95 window of Section 5.1. Static analysis sufficed for mean deflection, they judged, but two-way coupling was needed for the transient, and flexibility raised peak forces above rigid values. Neither computation was compared with a measurement; the hemisphere case follows an experiment that recorded flow and deformation unsynchronized and without gusts \citep{wood_experimental_2018}.

Where deformation is larger, coupled and static estimates diverge. For an 80 × 30 m air-supported vault under 12--18 m/s wind and 200--260 Pa internal differential pressure, Liu et al. \citep{liu_fluid-structure_2024} obtained with RANS that feeding deformation back to the flow multiplied static displacement by 1.30--1.89 and von Mises stress by 1.37--2.24; their fitted laws are geometry-specific and unchecked by measurement. Chen et al. \citep{chen_wind-induced_2022} took the one-way route, driving 345 nonlinear dynamic finite-element cases of spherical inflatable membranes with pressures measured on a rigid 1:100 model at \(\mathrm{Re}\) = 2.6--4.0×10\(^5\). Peak displacement migrated from crown to windward region and passed the \(L\)/40 limit at 19 m/s (60 m span, 300 Pa) before the 23.8 MPa strength was approached, and a nonlinear adjustment factor of only 1.00--1.07 sufficed for an equivalent static method. That factor rests on pressures measured on the undeformed shape, the pseudo-static hypothesis that Alsofi and Chner list among the error sources of a procedure that underestimated response variability \citep{alsofi_evaluation_nodate}. Stiffening trades displacement for stress: raising Chen's pressure from 300 to 450 Pa cut displacement by 33\% at 20 m/s but raised stress by 23\% (displacement rose 17\% at 15 m/s), Liu's mean displacement factor fell from 1.75 to 1.44 between 200 and 260 Pa, and the benefit of pretension in a PTFE radome saturated near 30 MPa while stress kept rising \citep{mingyang_dynamic_2021}.

At building scale the deformation reaches meters, but fidelity is confined to the mean. Fang et al. \citep{fang_dynamic_2025} coupled a finite-element model of a 142 × 38 × 15 m air-supported gymnasium to LES and checked it against typhoon monitoring data at 12.56 m/s. Mean displacement and cable force agreed within 3.7\% and 8.8\%, yet mean pressure errors reached 88\% and the standard deviations of pressure and displacement were overestimated by up to 278\% and 49\%. At an unvalidated 33 m/s, a 6.9-fold rise in dynamic pressure, maximum deformation grew from 0.27 to 1.46 m and the mean maximum cable force from 28.11 to 110.41 kN. Whether flexibility calms or amplifies the load depends on the statistic. Partitioned LES of a suspended roof \citep{wu_computation_2008} and a flat long-span roof \citep{takadate_steady_2019} both give lower fluctuating pressure than the rigid case (root-mean-square pressure coefficient 0.22--0.42 against 0.32--0.53 in the first, at \(\mathrm{Re}\) = 2.07×10\(^5\) with length not stated), whereas De Nayer et al.~found higher net-pressure extremes under a gust; no study reports both on one structure. Prescribed oscillations of 0.29--2.85\% of the span on a hypar roof gave aerodynamic damping nonlinear in amplitude, so linear models underestimate the response \citep{yang_nonlinear_2021}. In the RANS model of He and Shen \citep{he_wind_2017}, first-mode damping of a gas holder fell from 0.65\% to 0.018\% between 10 and 34 m/s with fluid--structure interaction, against 4.48--4.81\% without it, yet only its CFD step was verified, on a rigid cap.

Coupling methods span a wide range of cost. A closed-form quasi-steady buffeting solution for slender structures is accurate to about 10\% for complex modes but excludes vortex shedding \citep{solari_gust_2021}. Ortega et al. \citep{ortega_efficient_2019} paired potential flow and a Stratford separation criterion with a finite-element solver including wrinkling and solved an inflatable hangar at \(\mathrm{Re}_D\) = 47×10\(^6\) (outer diameter \(D\)) in about 1 h of CPU time, stating that Eurocode loads overestimated displacements and reactions by more than a factor of two; the method errs by up to about 30\% in pressure coefficient below \(\mathrm{Re}_D\) = 1.6×10\(^5\). LES--finite-element coupling costs 47 h (finite elements) to 230 h (isogeometric) for the hemisphere \citep{de_nayer_fsi_2022}, about 1200 h and 500 GB for the hypar gust \citep{de_nayer_fluidstructure_2024}, and 104.5 and 340 h for two 60 s gymnasium runs on 32 cores \citep{fang_dynamic_2025}, about four orders of magnitude above the kite model, for different structures. Cost also limits fidelity: the hypar mesh (17.3 million cells) deviates 7--13\% in force coefficients from a 138-million-cell reference.

Read together, these studies support a conclusion that matters more than any single factor: the amplification of the response over a static estimate has two sources, and a Martian atmosphere changes only one of them. The first is deformation feedback, in which the flow reacts to the shape the structure takes; it produces the factors of 1.30--1.89 on displacement and 1.37--2.24 on stress that Liu et al. \citep{liu_fluid-structure_2024} obtained for the air-supported vault. The second is gust amplification, which comes from the fluctuations of the wind itself and appears even when the flow is not allowed to react, as in the displacement factors of 1.20--1.52 that Chen et al. \citep{chen_wind-induced_2022} obtained from a one-way analysis. All these factors were computed in air of 1.2 kg/m³, so none transfers as a number, but the mechanism behind the first depends on density in a way that can be followed. De Nayer et al. \citep{de_nayer_fsi_2022} could couple fluid and structure loosely because the structure-to-fluid density ratio of their silicone hemisphere was 857: the air is light relative to the structure, and its reaction to the motion is weak. For the same silicone at 0.020 kg/m³ the ratio would be about 5×10\(^4\). Deformation feedback should therefore weaken at the Martian mass ratio \(\mu^*\), an inference that no reviewed study tests by varying the density. If it holds, one-way methods, much cheaper than coupled ones, may suffice for structures where gas pressure carries the stiffness, and two-way coupling would be needed only for the unpressurized, creased, or partially inflated states of Section 4.2, which are where large deformation would occur. Gust amplification has no such reason to weaken, because it comes from the wind, and the Martian gust statistics needed to size it are not available: no validated exceedance model exists. Nor should a weaker feedback be read as a smaller problem.

Large strain is where this reasoning meets the limits of the solvers. In the hemisphere computation of De Nayer et al.~the apex strain exceeds the validity limit of the material model, the membrane element used for the hypar has no wrinkling model, and the solver that Saha et al. \citep{saha_fluid-structure_2023} applied to an inflatable aeroshell generated compressive wrinkles that the test did not show. The overlap matters: the states in which a Martian membrane would deform most are those in which present tools are least reliable. Both open questions, whether deformation feedback weakens at low density and whether the solvers hold at large strain, call for the same measurement: a time-resolved, synchronized record of flow and deformation under a controlled gust on a flexible membrane at matched \(\mathrm{Ca}_f\) and \(\mu^*\), against which to benchmark these solvers before their factors enter a design rule (Section 5.3).

\hypertarget{coupled-fsi-in-the-martian-context-the-critical-gap}{%
\subsection{Coupled FSI in the Martian Context: The Critical Gap}\label{coupled-fsi-in-the-martian-context-the-critical-gap}}

Fluid--structure interaction (FSI) has been studied for Mars mainly where a flexible body decelerates a vehicle, and there the work is Martian in motivation but terrestrial in conditions. Saha et al. \citep{saha_fluid-structure_2023} coupled incompressible large-eddy simulation to a finite-element solver for an 80 mm (\(D\)) Zylon aeroshell with a 70° flare and compared it with a blowdown test at \(\mathrm{M}\) = 0.3, \(U\) = 102 m/s, and \(\rho\) = 1.7 kg/m³ (\(\mathrm{Re}\) of order 10\(^5\) based on \(D\)). The torus swung at 51 Hz, driven by wake shedding rather than by the first structural mode (36.3 Hz), and only the elastic model reproduced coincident peaks in lift and pitching moment. The agreement rests, however, on a 700 MPa effective modulus tuned to the swing frequency and on a single angle of attack (0°), with compressive wrinkles the test did not show. Fujita et al. \citep{fujita_fluidstructure_2025} tuned 500 MPa for a closely related model against a measured 42.5 Hz, so the modulus is a fitting parameter, not a material property. The wake-forced mechanism and the coupling method transfer to Mars; the frequencies, moduli, and loads do not, because the test dynamic pressure is \(q\) ≈ 8.8 kPa whereas \(\mathrm{M}\) = 0.3 at the Martian surface density of 0.020 kg/m³ (\(a\) ≈ 240 m/s) gives only about 52 Pa.

On the surface the situation inverts: the atmosphere is Martian, but the structure is rigid, quasi-static, or itself the sensor. Pitre and Petculescu \citep{pitre_porous_2019} predicted wind noise at the center of a 1 m-radius porous hemispherical dome with a semi-empirical turbulence model driven by modeled winds at the Mars Science Laboratory site, finding that lowering wall porosity from 80\% to 40\% moves a secondary spectral peak from 0.4 to 3 Hz. The one flexible element, a possible solar-panel flutter mode near 1.4 Hz, was inferred from a single blurred Phoenix image and not simulated in detail. The wall is treated as static and flapping and separation are excluded, so this is an acoustic-filter analysis rather than FSI. Murdoch et al. \citep{murdoch_evaluating_2016} converted lift and drag on the InSight lander (\(\rho\) = 0.0155--0.022 kg/m³, \(U\) ≈ 3.5 m/s at 1.61 m) into ground tilt through a static elastic half-space; in a Monte Carlo analysis the mechanical noise stayed below the seismometer requirement more than 97\% of the time. Gunnlaugsson et al. \citep{gunnlaugsson_telltale_2008} came closest to a flexible body characterized at low pressure: a 10 mg Kapton cylinder on Kevlar fibers, tested at 1400 Pa in the case shown and modeled as a damped oscillator that predicts a 3 Hz Martian resonance amplifying wind fluctuations 6.5-fold. It is one of the first indirect aeroelastic measurements in a Martian environment, although the calibration was made under terrestrial gravity and Martian gravity entered only as a model parameter.

Terrestrial tunnel work on the membranes a habitat would use supplies the missing coupling, in air. A silicone hemisphere (\(D\) = 0.150 m, \(\mathrm{Re}\) = 5×10\(^4\)--10\(^5\)) shed vortices at \(\mathrm{St}\) = 0.37--0.44, approaching structural frequencies of 30--120 Hz \citep{wood_experimental_2018}; an ETFE hexagonal membrane locked in at \(U/(fL)\) = 1.95, with total damping falling from 0.54 to 0.41 \citep{li_flow_2025}; and a closed ETFE saddle lost aerodynamic damping from 3.43\% to 0.37\% as \(\mathrm{Re}\) rose from 1.38×10\(^5\) to 5.52×10\(^5\) \citep{qin_fluidstructure_2026}. The Strouhal number and the reduced velocity are dimensionless and carry over with the geometry; the frequencies, the 5--20 m/s tunnel speeds, and the 19--43 Pa inflation pressures do not. Hangar-scale modeling is equally terrestrial: the low-cost coupled tool of Flores and Ortega \citep{ortega_efficient_2019} (Section 5.2) solved an inflatable hangar in about 1 h, but against another code and a design standard rather than a measurement, and the fully turbulent flow behind its Stratford separation criterion would need revalidation at Martian densities about 60 times lower.

\begin{figure}
\hypertarget{fig:corpusgap}{%
\centering
\includegraphics[width=1\textwidth,height=\textheight]{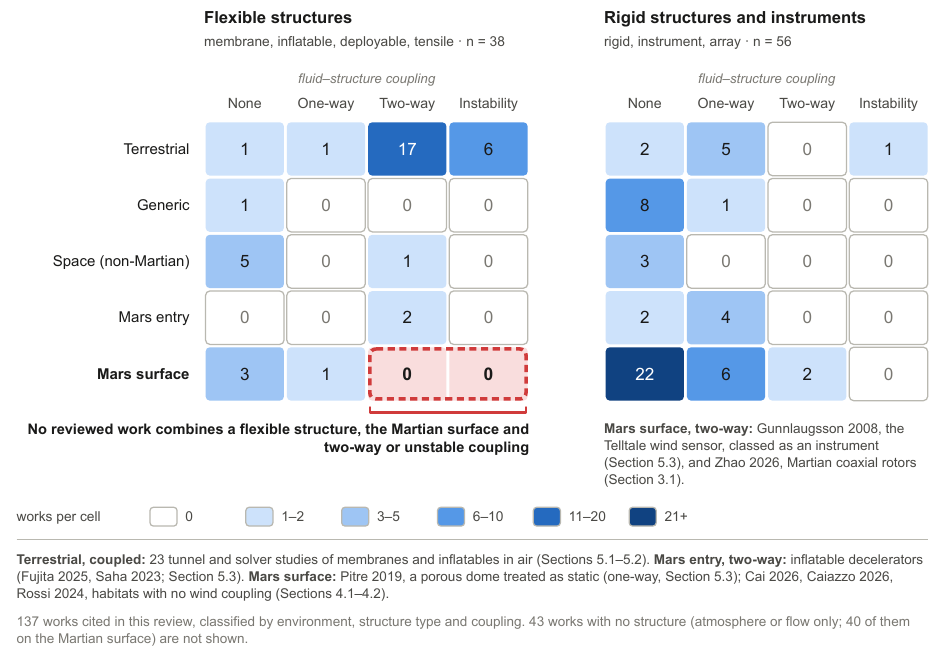}
\caption{Works cited in this review by environment and fluid--structure coupling, for flexible structures (membrane, inflatable, deployable, tensile) and for rigid structures and instruments. Coupled studies of flexible structures exist in terrestrial air and for Mars entry; on the Martian surface the flexible cells with two-way or unstable coupling are empty (dashed outline). Works with no structure, on the atmosphere or the flow only, are not shown.}\label{fig:corpusgap}
}
\end{figure}

The disconnect is therefore narrower than ``no FSI exists for Mars''. Two-way coupled solvers do reproduce a measured swing frequency \citep{saha_fluid-structure_2023}, but only after calibration, in air 85 times denser than the Martian surface, at \(q\) nearly three orders of magnitude above the 9 Pa of a 30 m/s surface wind. Studies at Martian conditions compute loads on bodies that do not deform in the model \citep{murdoch_evaluating_2016, pitre_porous_2019}, and reviews confirm the absence: the only quantified inflatable flow condition is a 6.1 m torus deployed at \(\mathrm{M}\) = 4.08 in Earth's atmosphere \citep{litteken_inflatable_2019}, and no validated surface-habitat data exist \citep{caiazzo_structures_2026}. No reviewed study joins a flexible surface structure, a Martian-density flow, and two-way coupling, and decelerator FSI cannot stand in for it, because its calibrated moduli, frequencies, and loads belong to a different \(\mathrm{Ca}_f\) and mass ratio \(\mu^*\). Figure~\ref{fig:corpusgap} places this absence in the reviewed literature as a whole: of the 137 works cited in this review, 23 couple a flexible structure to the flow in terrestrial air and two do so for Mars entry, whereas on the Martian surface flexible structures appear only without wind coupling or, in the porous dome, as a static wall. What is missing is a flexible hemisphere or hypar tested in a low-density CO\(_2\) tunnel at matched \(\mathrm{Ca}_f\) and \(\mu^*\), recording deformation and modal frequency synchronously under a controlled gust, to benchmark a partitioned solver whose modulus is measured independently.

\hypertarget{from-the-reviewed-evidence-to-design-loads}{%
\section{From the Reviewed Evidence to Design Loads}\label{from-the-reviewed-evidence-to-design-loads}}

Sections 2--5 reviewed the forcing, the flow, the structures and their coupling one at a time. A design load needs them joined in a chain: a statistic of the wind becomes a design speed at a stated return period, the speed becomes a pressure on a given shape, the pressure becomes a response through the dynamics of the structure, and the response is judged against a reliability target. This section reads the reviewed literature against the links of that chain. It introduces no data or model of its own. It collates the wind inputs, load models and design parameters that the reviewed studies adopt or report (Tables 4 and 6), compares them across studies, and classifies each link as supplied for Mars, supplied only for terrestrial conditions, or missing (Table~\ref{tbl:load-chain}). Section 6.1 deals with the wind input, Section 6.2 with the load model and Section 6.3 with the design format; the conclusions and research lines that follow from them are collected in Section 7.

\hypertarget{the-wind-input-records-models-and-design-speeds}{%
\subsection{The Wind Input: Records, Models and Design Speeds}\label{the-wind-input-records-models-and-design-speeds}}

Table~\ref{tbl:wind-inputs} collects the wind statistics and the design wind inputs that the reviewed studies report for the Martian surface. Three features of the set matter for design.

The parent distribution is known at a few sites, and only in its body. Weibull fits exist for Viking Lander 2 \citep{lorenz_martian_1996}, for Gale \citep{viudez-moreiras_gale_2019-1} and for Jezero compared with InSight \citep{viudez-moreiras_winds_2022}. Where reported, their shape parameters are 1.22--1.73, below the value near 2 typical of terrestrial winds, and their scale parameters run from 2.6 m/s in quiescent periods at Viking Lander 2 to 8.12 m/s in Gale's windiest hour. The fits differ in site, height, sampling and fitting method as well as in climate, so the atmosphere alone cannot explain their differences, and none was built to describe the tail. The Viking fit ignores direction and short-term variability, and the Gale fit, which resolves midday exceedance probabilities near the equinoxes down to about 1\% at 20 m/s, recovers only winds from the front hemisphere of the rover.

The tail belongs to other events. The largest winds measured at the surface come from convective vortices and gust fronts rather than from the sustained wind: vortex gusts of 14--31 m/s at InSight \citep{baker_vortex-dominated_2021}, vortex peaks up to 9.2 times the background wind at Jezero \citep{viudez-moreiras_winds_2022}, and saltation only during vortex passages, at peak winds of 30.5 and 31.5 m/s \citep{charalambous_vortex-dominated_2021}. The occurrence of vortices is well constrained as a power law in pressure drop, with more than 6000 events above 0.35 Pa in 400 sols and a deepest drop of 9.18 Pa \citep{spiga_study_2021, lorenz_whirlwinds_2021}, but no study converts that law into a wind speed with an exceedance probability. Orbital tracking extends the envelope to about 44 m/s, as a translation speed of dust devils rather than a wind at a stated height \citep{bickel_dust_2025}. Synoptic outliers aloft, such as the tailwind above 20 m/s needed to match the dispersal of the Phoenix entry hardware \citep{paton_measurement_2018}, have no established relation to the surface population (Section 2.3).

Design practice has filled the gap with record maxima. The structural studies adopt the Viking 1 maximum of 25.9 m/s over 350 sols \citep{soureshjani_martian_2022}, the pooled maxima of Viking 1, Viking 2 and InSight, 23.2--27.76 m/s from about 3.5 Martian years at three sites, combined as a worst case \citep{soureshjani_martian_2023}, or 30 m/s at 40 m height in a CFD worst case \citep{janabadi_structural_2025}. None of these inputs carries a return period, a gust factor or a wind safety factor. Nor do they share a reference: the records were taken at 1.5--1.6 m with sampling between 0.25 Hz and hourly means, whereas a terrestrial basic speed is a 10 min mean at 10 m \citep{torrielli_uncertainties_2023}. The only shear law offered is a Hellmann exponent of 0.20 derived for a Viking 2-type plain \citep{soureshjani_martian_2023}, and the Monin--Obukhov similarity that would support a logarithmic conversion does not fully close for Mars \citep{stott_dissipation_2026}. Models do not fill the gap either. For a single site they spread from 11 to 19 m/s in annual maximum wind and by a factor of four in roughness length \citep{newman_multi-model_2021}, and where they were checked against surface records they underpredicted the wind by 2--4 m/s \citep{newman_winds_2017}; both margins rival the design inputs themselves (Section 2.1).

Read across Table~\ref{tbl:wind-inputs}, the evidence describes the Martian surface wind well enough to compare sites and seasons, but not to design against. A design speed for a stated return period, height and averaging time would need a joint extreme-value model of the vortex tail, the gust fronts and the synoptic outliers, fitted to records longer than the 3.5 Martian years now pooled and taken at more than the two sites with vortex statistics, together with a shear law validated for Martian roughness (Sections 2.2 and 2.3).

\begin{longtable}[]{@{}
  >{\raggedright\arraybackslash}p{(\columnwidth - 10\tabcolsep) * \real{0.14}}
  >{\raggedright\arraybackslash}p{(\columnwidth - 10\tabcolsep) * \real{0.16}}
  >{\raggedright\arraybackslash}p{(\columnwidth - 10\tabcolsep) * \real{0.11}}
  >{\raggedright\arraybackslash}p{(\columnwidth - 10\tabcolsep) * \real{0.13}}
  >{\raggedright\arraybackslash}p{(\columnwidth - 10\tabcolsep) * \real{0.26}}
  >{\raggedright\arraybackslash}p{(\columnwidth - 10\tabcolsep) * \real{0.20}}@{}}
\caption{Wind statistics and design wind inputs reported in the reviewed literature for the Martian surface.\label{tbl:wind-inputs}}\tabularnewline
\toprule
Source & Site and record & Height, sampling & Quantity & Value & Use as a design input \\
\midrule
\endfirsthead
\toprule
Source & Site and record & Height, sampling & Quantity & Value & Use as a design input \\
\midrule
\endhead
Lorenz \citep{lorenz_martian_1996} & Viking Lander 2, 1050 sols & 1.6 m, hourly means & Weibull shape \(k\), scale \(c\) & \(k\) = 1.58, \(c\) = 2.6 m/s (quiescent); 1.48, 7.45 m/s (windy); 1.22, 3.85 m/s (whole record) & parent distribution; no direction or short-term variability \\
\rowcolor{tablestripe}Viúdez-Moreiras et al. \citep{viudez-moreiras_gale_2019-1} & Gale, REMS, sols 9--1474 & 1.5 m, 0.25 Hz & Weibull \(k\), \(c\); exceedance & \(k\) = 1.73, \(c\) = 6.87 m/s (annual); \(c\) = 8.12 m/s (windiest hour); midday equinox exceedance of 10, 15, 20 m/s: 30--35\%, 5--7\%, below 1\% & front-hemisphere winds only; tail resolved to about 1\% \\
Viúdez-Moreiras et al. \citep{viudez-moreiras_winds_2022} & Jezero (MEDA) against InSight (TWINS) & --- & Weibull \(c\); vortex peaks & \(c\) = 3.57 against 6.20 m/s; vortex peaks 2--24 m/s, up to 9.2 times the background & mean calmer at Jezero; extremes set by vortices \\
\rowcolor{tablestripe}Spiga et al. \citep{spiga_study_2021}; Lorenz et al. \citep{lorenz_whirlwinds_2021} & InSight, 400 sols & pressure & vortex pressure drops & more than 6000 drops above 0.35 Pa, power law of exponent 3.4 ± 0.3; deepest 9.18 Pa & occurrence statistics; no wind speed \\
Baker et al. \citep{baker_vortex-dominated_2021}; Charalambous et al. \citep{charalambous_vortex-dominated_2021} & InSight & --- & vortex gusts; winds at saltation & 14--31 m/s; 30.5 and 31.5 m/s & measured extremes; no return period \\
\rowcolor{tablestripe}Bickel et al. \citep{bickel_dust_2025} & orbital (CaSSIS, HRSC), 373 of 1039 dust devils & none (translation) & migration speed & up to about 44 m/s (means of about 11 and 18 m/s by two methods) & upper envelope; not a wind at a stated height \\
Paton et al. \citep{paton_measurement_2018} & entry sites & descent & wind from jettisoned hardware & below 8 m/s; above 20 m/s at Phoenix & aloft; no relation to the surface population \\
\rowcolor{tablestripe}Newman et al. \citep{newman_multi-model_2021} & Jezero, nine simulations, seven models & model & annual maximum wind; roughness length & 11--19 m/s; 0.0074--0.030 m & inter-model spread \\
Soureshjani and Massumi \citep{soureshjani_martian_2022} & Viking Lander 1, 350 sols & lander record & design speed & 25.9 m/s, \(q\) = 6.70 Pa at 0.016 times terrestrial density & adopted for a shell; record maximum \\
\rowcolor{tablestripe}Soureshjani et al. \citep{soureshjani_martian_2023} & Viking 1, Viking 2, InSight, about 3.5 Martian years & lander records & record maxima; shear & 25.9, 23.2, 27.76 m/s; Hellmann exponent 0.20 & worst-case combination; no return period \\
Janabadi et al. \citep{janabadi_structural_2025} & CFD, CO₂ at 205 K, 0.020 kg/m³ & 40 m & worst-case speed & 30 m/s, wind pressure 5.42 Pa & adopted for a habitat unit \\
\rowcolor{tablestripe}Rossi et al. \citep{rossi_computational_2024} & Mawrth Vallis & --- & wind load & 630 Pa on the regolith shield & would need a speed near the sound speed at Martian density \\
\bottomrule
\end{longtable}

\hypertarget{the-load-model-what-terrestrial-practice-supplies}{%
\subsection{The Load Model: What Terrestrial Practice Supplies}\label{the-load-model-what-terrestrial-practice-supplies}}

The terrestrial procedures that turn a turbulent wind into a design load are reviewed here for their transferability, not for their numbers.

\begin{itemize}
\tightlist
\item
  \textbf{Gust response factors.} Solari \citep{solari_gust_2018} gives the gust response factor and the equivalent static force in closed form for the along-wind, across-wind and torsional directions, and shows that the last two can govern: a factor of 32.78 across wind against 4.817 along wind for a bridge deck. Solari and Martín \citep{solari_gust_2021} generalize the equivalent-spectrum approach to any mode shape, at errors between a few percent and about 10\%. Both procedures are quasi-steady and exclude vortex shedding.
\item
  \textbf{Membranes.} The only design format found is the equivalent-static method of Chen et al. \citep{chen_wind-induced_2022}, regressed in terrestrial air for spans of 60--100 m and internal pressures of 300--450 Pa, with gust response factors of 1.20--1.52 and nonlinear adjustment factors of 1.00--1.07. Discrete-gust fluid--structure computations prescribe the gust rather than drawing it from a wind statistic \citep{de_nayer_fsi_2022, fang_dynamic_2025}.
\item
  \textbf{Uncertainty propagation.} Monte Carlo and first-order second-moment methods agree on the response scatter of a tall chimney, which is dominated by the turbulence variance \citep{pagnini_gust_2002}. In a design format for an offshore tower, placing all the load uncertainty on wind speed underestimated the annual failure probability by almost 20\%. Measured damping (coefficient of variation about 51\%) lowered that probability by about 10\%, whereas the aerodynamic moment coefficient was negligible \citep{torrielli_uncertainties_2023}.
\end{itemize}

Each of these procedures is independent of the atmosphere, but each input it needs is calibrated on Earth (Table~\ref{tbl:load-chain}).

\begin{itemize}
\tightlist
\item
  \textbf{Friction velocity.} The worked examples assume 2 m/s, against 0.25--0.50 m/s inferred for Mars \citep{martinez_characterization_2009}.
\item
  \textbf{Turbulence and coherence.} The examples use terrestrial turbulence and coherence coefficients. On Mars a turbulence intensity of about 22\% is expected 2 m above the surface \citep{gunnlaugsson_telltale_2008} and a nocturnal episode of 0.17 has been isolated from the Perseverance microphone \citep{stott_wind_2023}, but no reviewed study reports the spatial coherence of surface turbulence.
\item
  \textbf{Force coefficients.} Their dependence on the Reynolds number is not verified in the examples, and no force or pressure coefficient has been measured for a wind-engineering shape at the Martian Reynolds number, where curved shapes sit in or below the critical range (Section 3.1).
\end{itemize}

For light structures two further inputs are terrestrial:

\begin{itemize}
\tightlist
\item
  \textbf{Damping.} No study has measured it at Martian density, and in air it depends on the flow: on a closed ETFE saddle the aerodynamic part of the damping dropped from 3.43\% to 0.37\% with increasing wind speed \citep{qin_fluidstructure_2026}.
\item
  \textbf{Amplification of the response.} The factors were obtained in air of 1.2 kg/m³ or denser, as 1.30--1.89 on displacement from deformation feedback \citep{liu_fluid-structure_2024} and 1.20--1.52 from gusts in a one-way analysis \citep{chen_wind-induced_2022} (Section 5.2).
\end{itemize}

The terrestrial ranking of uncertainties need not survive the transfer either. In the offshore design format the measured damping changed the failure probability by about 10\% and the aerodynamic coefficient by a negligible amount \citep{torrielli_uncertainties_2023}; on Mars neither quantity has been measured, so the ranking itself is open. What transfers is therefore the format. The gust response factor, the equivalent static load and the propagation of uncertainty can be applied as they stand once Martian inputs exist, and the inputs they need define a set of measurements rather than a new theory.

\begin{longtable}[]{@{}
  >{\raggedright\arraybackslash}p{(\columnwidth - 8\tabcolsep) * \real{0.17}}
  >{\raggedright\arraybackslash}p{(\columnwidth - 8\tabcolsep) * \real{0.24}}
  >{\raggedright\arraybackslash}p{(\columnwidth - 8\tabcolsep) * \real{0.31}}
  >{\raggedright\arraybackslash}p{(\columnwidth - 8\tabcolsep) * \real{0.18}}
  >{\raggedright\arraybackslash}p{(\columnwidth - 8\tabcolsep) * \real{0.10}}@{}}
\caption{Links of a wind-load chain: terrestrial practice reviewed, Martian evidence in the reviewed literature, and status for Mars.\label{tbl:load-chain}}\tabularnewline
\toprule
Link & Terrestrial practice (reviewed) & Martian evidence & Status for Mars & Sections \\
\midrule
\endfirsthead
\toprule
Link & Terrestrial practice (reviewed) & Martian evidence & Status for Mars & Sections \\
\midrule
\endhead
Parent wind distribution & Weibull fit at a reference height & Weibull fits at 1.5--1.6 m; \(k\) = 1.22--1.73 where reported \citep{lorenz_martian_1996, viudez-moreiras_gale_2019-1} & available, short records at few sites & 2.3, 6.1 \\
\rowcolor{tablestripe}Design speed for a stated return period & extreme-value analysis of 10 min means at 10 m \citep{torrielli_uncertainties_2023} & record maxima of 23.2--27.76 m/s pooled from about 3.5 Martian years \citep{soureshjani_martian_2023}; vortex tail known as a power law in pressure \citep{spiga_study_2021} & missing & 2.3, 6.1 \\
Height and averaging conversion & logarithmic or power law & Hellmann exponent 0.20 for one terrain type \citep{soureshjani_martian_2023}; Monin--Obukhov similarity does not fully close \citep{stott_dissipation_2026} & partial & 2.2, 6.1 \\
\rowcolor{tablestripe}Turbulence intensity, spectrum and coherence & codified & intensity about 22\% expected at 2 m \citep{gunnlaugsson_telltale_2008}; microphone-derived series \citep{stott_wind_2023}; no spatial coherence & begun & 2.2, 3.1 \\
Force and pressure coefficients & wind-tunnel data; codes for supercritical flow & none for wind-engineering shapes at the Martian Reynolds number & missing; measurable in terrestrial tunnels at matched Reynolds number & 3.1, 3.3 \\
\rowcolor{tablestripe}Gust response factor, equivalent static load & closed-form, quasi-steady \citep{solari_gust_2018, solari_gust_2021}; membranes: factors of 1.20--1.52 \citep{chen_wind-induced_2022} & none & format transfers; calibration terrestrial & 5.2, 6.2 \\
Structural and aerodynamic damping & measured on prototypes & none at Martian density; in air, aerodynamic damping varies with the flow \citep{qin_fluidstructure_2026} & missing & 4.2, 5.1 \\
\rowcolor{tablestripe}Amplification by coupling (light structures) & coupled-solver factors, e.g.~1.30--1.89 on displacement \citep{liu_fluid-structure_2024} & none at Martian density & terrestrial only & 5.2, 5.3 \\
Uncertainty propagation & Monte Carlo, first-order second moment \citep{pagnini_gust_2002}; design-format reliability \citep{torrielli_uncertainties_2023} & none & method transfers; ranking of uncertainties open & 6.2 \\
\rowcolor{tablestripe}Reliability target and partial factors & EN 1990, ASCE 7 & indices only for asteroid impact: 6.13 annual, 5.57 over 30 years \citep{soureshjani_martian_2022, soureshjani_martian_2023} & missing for wind & 6.3 \\
Design life & fixed by the code & from 460 surface days to 5--10 years across concepts \citep{bell_mars_2005, amini_space-technological_2023}; listed as open \citep{wu_comprehensive_2024} & missing & 1.1, 6.3 \\
\bottomrule
\end{longtable}

\hypertarget{the-design-format-what-a-martian-code-could-inherit}{%
\subsection{The Design Format: What a Martian Code Could Inherit}\label{the-design-format-what-a-martian-code-could-inherit}}

The reviewed habitat studies already borrow the terrestrial limit-state format, but piecemeal and with parameters that differ by large factors (Table~\ref{tbl:design-parameters}). The comparison supports four findings.

\textbf{The governing action is a pressure-vessel load, and its magnitude is a design choice.} The reviewed studies of pressurized shells take the interior--exterior pressure difference as the governing load \citep{noor_structures_2000, rossi_computational_2024, caiazzo_structures_2026}. Under the 101 kPa differential, the membrane of Rossi et al.~displaces 6.6 cm against a roof limit of 20 cm, whereas their 630 Pa wind load moves the regolith shield by 4×10⁻⁵ m; that load is itself an outlier, which would need a speed near the sound speed at Martian density (Section 4.1). The pressure, however, is not fixed by the environment: the concepts compiled by Caiazzo et al.~work between 17.2 and 62 kPa, whereas the optimum they quote, 101 kPa, comes from a lunar context.

\textbf{The cover balances only part of that pressure, and anchorage is unsized.} On the Moon, Benaroya et al. \citep{benaroya_engineering_2002} found that the regolith cover balances only 10--20\% of a pressurization of about 103 kPa, while radiation protection alone requires at least 2.5 m of it. On Mars Rossi et al.~adopt 1 m of cover, and Caiazzo et al.~tabulate the regolith bulk density, 1650 ± 350 kg/m³, that would turn a thickness into a balancing pressure, but no reviewed source quantifies the balanced fraction at Martian gravity (Section 4.1). The foundation of a covered, pressurized shell would then be governed by uplift and its anchorage rather than by bearing capacity, and none of the reviewed works sizes them.

\textbf{Safety formats are borrowed by analogy and span a factor of about five.}

\begin{itemize}
\tightlist
\item
  Rossi et al.~adopt a structural safety factor of 1.25 with deflection limits taken from EN 1990, span/300 for interior floors and span/100 for roofs.
\item
  Across the concepts compiled by Caiazzo et al.~the factors are 3--6, and one 7 m TransHab test article withstood 413 kPa of internal pressure without failing.
\item
  The only reliability indices in the reviewed design literature belong to asteroid impact: 6.13 for an annual probability of 4.32×10⁻¹⁰ \citep{soureshjani_martian_2022} and 5.57 over 30 years, set against 5.07 for aerospace elements \citep{soureshjani_martian_2023}.
\item
  The design life that such an index presupposes is not fixed. The missions assumed range from 460 surface days \citep{bell_mars_2005} and a 600-day mission \citep{rossi_computational_2024} to 5--10 years \citep{amini_space-technological_2023}. Cohen \citep{cohen_first_2015} found that by 2015 no program had yet set out a complete and stable definition of the habitat design problem, and the most recent review of construction materials still counts safety levels and service life among its open problems \citep{wu_comprehensive_2024}.
\item
  Resistances come from simulants and from the literature, with tensile strengths of 3.92 MPa for sulfur concrete \citep{soureshjani_sustainable_2023} and 14 MPa for sintered basalt \citep{janabadi_structural_2025}, because no Martian regolith sample has been returned (Section 4.1).
\end{itemize}

\textbf{Two design situations have no terrestrial counterpart.} Launch and landing constrain geometry and mass before any load at the site is considered: 13.7 m surface modules follow from a launcher lifting at least 200 t \citep{bell_mars_2005}, and a 98 t inflatable was checked against a 100 t payload \citep{rossi_computational_2024}. Dust, in turn, acts on function more than on strength. Landis \citep{landis_mars_1998} cites array power losses of 22--89\% over 2 years, recommends arrays at least 20 cm above the ground, and attributes to Gaier et al.~a wind of 35 m/s for removing deposited dust, which exceeds almost every lander-recorded maximum. Abrasion of coverglass dominates only above 85 m/s \citep{gaier_effect_1991}, and the saltation thresholds of Section 2.4 depend on how threshold is defined.

These findings fix an order of dependency.

\begin{enumerate}
\def\labelenumi{\arabic{enumi}.}
\tightlist
\item
  A reference mission with its design life comes first, because exceedance probabilities and reliability targets scale with it.
\item
  The pressure-governed shell, the only case for which most inputs exist, can then be written into the terrestrial limit-state format as soon as its design pressure, cover thickness, anchorage and simulant-derived resistances are set.
\item
  The wind chain of Sections 6.1 and 6.2 has to be closed next for exposed and unpressurized elements, with force coefficients measured at the Martian Reynolds number (Section 3.1) and response factors obtained at Martian density (Section 5).
\item
  Reliability targets and partial factors can only come last. Set earlier, they would calibrate the present spread of 1.25 to 6 rather than a measured uncertainty.
\end{enumerate}

\begin{longtable}[]{@{}
  >{\raggedright\arraybackslash}p{(\columnwidth - 12\tabcolsep) * \real{0.12}}
  >{\raggedright\arraybackslash}p{(\columnwidth - 12\tabcolsep) * \real{0.13}}
  >{\raggedright\arraybackslash}p{(\columnwidth - 12\tabcolsep) * \real{0.14}}
  >{\raggedright\arraybackslash}p{(\columnwidth - 12\tabcolsep) * \real{0.16}}
  >{\raggedright\arraybackslash}p{(\columnwidth - 12\tabcolsep) * \real{0.17}}
  >{\raggedright\arraybackslash}p{(\columnwidth - 12\tabcolsep) * \real{0.10}}
  >{\raggedright\arraybackslash}p{(\columnwidth - 12\tabcolsep) * \real{0.18}}@{}}
\caption{Design parameters adopted in the reviewed habitat studies (Martian unless stated).\label{tbl:design-parameters}}\tabularnewline
\toprule
Study & Structure & Design pressure & Wind or other load input & Safety or reliability format & Design life or mission & Cover, material, mass \\
\midrule
\endfirsthead
\toprule
Study & Structure & Design pressure & Wind or other load input & Safety or reliability format & Design life or mission & Cover, material, mass \\
\midrule
\endhead
Noor et al. \citep{noor_structures_2000} & inflatable habitats (Moon, Mars) & pressure vessel; external pressure below 1\% of internal on Mars & --- & --- & --- & --- \\
\rowcolor{tablestripe}Benaroya et al. \citep{benaroya_engineering_2002} & lunar base concepts & about 103 kPa & none (no atmosphere) & mass-based criterion & --- & cover of at least 2.5 m for radiation; balances 10--20\% of the pressure at 1.62 m/s² \\
Bell and Hines \citep{bell_mars_2005} & surface modules & --- & --- & --- & 460 surface days & 13.7 m modules; launcher of at least 200 t; 100 t landed elements \\
\rowcolor{tablestripe}Cohen \citep{cohen_first_2015} & habitat architectures, 1989--2015 & --- & --- & --- & 500--600 days (1995 reference) & 7.5 m modules \\
Soureshjani and Massumi \citep{soureshjani_martian_2022} & surface structures & --- & 25.9 m/s, \(q\) = 6.70 Pa & reliability index 6.13 (asteroid impact, annual probability 4.32×10⁻¹⁰) & --- & --- \\
\rowcolor{tablestripe}Soureshjani et al. \citep{soureshjani_martian_2023} & low, dome-like structures & --- & 23.2--27.76 m/s pooled maxima; Hellmann 0.20; worst-case combination & index 5.57 over 30 years (impact) against 5.07 for aerospace elements & 30 years (reliability horizon) & --- \\
Soureshjani et al. \citep{soureshjani_sustainable_2023} & in situ concrete shells & 1 atm (101,325 Pa) & none & tensile limit 3.92 MPa & --- & sulfur concrete, \(E\) = 6.5 GPa \\
\rowcolor{tablestripe}Amini et al. \citep{amini_space-technological_2023} & cluster of ten hexagonal units & double-layer vessel, interspace at 80\% of 1 atm & CFD and wind-tunnel checks deferred & --- & 5--10 years & printed regolith \\
Rossi et al. \citep{rossi_computational_2024} & inflatable habitat, Mawrth Vallis & 101 kPa & 630 Pa on the shield & EN 1990 deflection limits (1/300, 1/100); safety factor 1.25 & 600-day mission & 1 m cover; 98 t against a 100 t payload \\
\rowcolor{tablestripe}Janabadi et al. \citep{janabadi_structural_2025} & habitat unit of Amini et al. & 100.3 kPa difference & 30 m/s at 40 m, 0.020 kg/m³: 5.42 Pa & peak utilization reduced to 88--92\% (end point uncertain) & --- & sintered basalt, \(E\) = 73 GPa, tensile strength 14 MPa \\
Caiazzo et al. \citep{caiazzo_structures_2026} & concepts reviewed & 17.2--62 kPa (optimum quoted at 101 kPa, lunar context) & --- & safety factors 3--6; 7 m TransHab article tested to 413 kPa & --- & regolith 1650 ± 350 kg/m³ \\
\rowcolor{tablestripe}Wu et al. \citep{wu_comprehensive_2024} & space concretes & --- & --- & safety levels and service life listed as open & open & compressive strength 32--50 MPa (sulfur concrete), 32.2 MPa (Martian-soil geopolymer) \\
\bottomrule
\end{longtable}

\hypertarget{conclusions-and-outlook}{%
\section{Conclusions and Outlook}\label{conclusions-and-outlook}}

\hypertarget{state-of-the-art-and-key-disconnects}{%
\subsection{State of the Art and Key Disconnects}\label{state-of-the-art-and-key-disconnects}}

Three premises are established firmly enough to build on. First, pressurization, not wind, sizes a habitat shell: computed wind pressures of 5.42 and 6.70 Pa \citep{janabadi_structural_2025, soureshjani_martian_2022} lie four orders of magnitude below a pressure difference near 100 kPa, and the conclusion survives a factor-two error in the near-surface wind speed (Section 4.1). Second, surface wind is a continuum, incompressible problem at low Reynolds number. For \(U\lesssim30\) m/s, \(\mathrm{M}\lesssim0.13\) and a 1 m body has \(\mathrm{Kn}\approx10^{-5}\), but \(\mathrm{Re}\) is 35--40 times lower than on Earth, \(10^2\)--\(10^6\) by size, where laminar separation and the state of the boundary layer govern the loads and curved bodies sit in or below the critical range that terrestrial pressure coefficients avoid (Section 3.1); rarefaction is confined to thin edges, films, fibers, sensing elements and grains, which reach the slip and transitional regimes (Section 3.2). Third, terrestrial aeroelastic evidence on light membranes transfers as mechanism, not as magnitude. Lock-in at reduced velocities of 0.8--1.95 with collapsing damping, buffeting at prototype similarity, and the distinction between deformation feedback and gust amplification carry over with the geometry, whereas every threshold speed, damping value and amplification factor was obtained in air of 1.2 kg/m³ or denser, where \(\mathrm{Ca}_f\) is about 60 times larger and \(\mu^*\) about 60 times smaller than on Mars (Sections 5.1 and 5.2).

The first disconnect lies between atmospheric science and design loads. General circulation and mesoscale models reproduce the mean meridional circulation and the seasonal thermodynamic cycle, but at a single site they disagree on the near-surface wind, with annual maxima of 11--19 m/s at Jezero and roughness lengths spanning a factor of four \citep{newman_multi-model_2021}, and they differ from measurements by 2--4 m/s \citep{newman_winds_2017} (Section 2.1). Boundary-layer scales are inferred through similarity closures calibrated on Earth, no lander has measured a turbulent flux directly, and the first direct dissipation measurements show that Monin--Obukhov similarity does not fully close for Mars \citep{stott_dissipation_2026} (Section 2.2). Convective vortices are well constrained statistically, with pressure drops that follow a power law \citep{spiga_study_2021}, but no exceedance model extends that tail, together with the gust fronts and the synoptic outliers, to a return period (Section 2.3). Design practice therefore adopts record maxima of 23.2, 25.9 and 27.76 m/s, pooled from about 3.5 Martian years at three sites, measured at 1.5--1.6 m rather than at a reference height, and combined without return period, gust factor or wind safety factor \citep{soureshjani_martian_2023} (Sections 1.1 and 6.1). At the ground, threshold friction velocities for saltation measured in the same facility differ about two-fold, a difference of definition rather than of measurement \citep{greeley_threshold_1980, swann_experimentally_2020}, so whether a recorded wind moves sand depends on the threshold adopted (Section 2.4).

The second disconnect lies between structural evidence and Martian density. Every flexible-structure validation reviewed here was made in terrestrial air (Sections 5.1 and 5.2). The fluid--structure interaction motivated by Mars concerns decelerators, validated at \(\mathrm{M}=0.3\) in air about 85 times denser than the Martian surface and with moduli fitted to the measured frequency \citep{saha_fluid-structure_2023}; the studies made at Martian conditions treat bodies that do not deform in the model \citep{murdoch_evaluating_2016, pitre_porous_2019}, and the closest approach to a flexible body characterized at low pressure is a 10 mg wind sensor \citep{gunnlaugsson_telltale_2008} (Section 5.3). The states in which a light structure is most compliant, creased, partially inflated or unpressurized, have a gas-supplied stiffness of the order of the wind pressure and no measured wind response at Martian density (Section 4.2). No reviewed study joins a flexible surface structure, a Martian-density flow and two-way coupling. Nor can the facilities supply that conjunction yet: conventional tunnels reach the Martian Reynolds number only in terrestrial air; the low-pressure tunnel reaches it in air near 288 K, on rigid 50 mm models, in runs of about one second \citep{anyoji_development_2009}; and of the chambers that hold Martian density at meter scale, MARSWIT cannot be cooled and AWTS-II cannot deliver a uniform flow above about 18 m/s \citep{holstein-rathlou_environmental_2014} (Section 3.3). No reviewed code has been validated against a measurement at Martian density.

Between the two disconnects sits the load model itself, whose terrestrial procedures would turn a Martian wind into a design load and transfer as formats, not as numbers. Gust response factors, equivalent static loads and the propagation of uncertainty are independent of the atmosphere, but every input they need, from friction velocity and turbulence to force coefficients, damping and coupling factors, has been obtained on Earth, and the only reliability indices in the Martian design literature belong to asteroid impact (Sections 6.2 and 6.3).

Read against one another, the sections also leave three inputs unreconciled. A 30 m/s wind gives a computed wind pressure of 5.42 Pa on the habitat of Janabadi et al.~at 0.020 kg/m³ \citep{janabadi_structural_2025} (Sections 1.1 and 4.1), whereas the free-stream dynamic pressure at the same speed and density is about 9 Pa (Sections 4.2 and 5.3). The two are different quantities, a pressure computed on the structure and the dynamic pressure of the free stream, and the source reports no pressure coefficient that would relate them. A 630 Pa wind load applied to a regolith shield \citep{rossi_computational_2024} would need a speed near the sound speed at Martian density and is comparable with neither (Section 4.1). And the lower saltation thresholds of the latest tunnel campaign are exceeded by winds recorded at Viking Lander 2 and at Gale (Section 2.4), whereas the two saltation events measured at InSight, at peak winds of 30.5 and 31.5 m/s, roughly match the classical fluid threshold of Shao and Lu \citep{charalambous_vortex-dominated_2021} (Section 2.3); sites, grains and threshold definitions differ, and no measurement yet separates them.

\hypertarget{open-gaps-and-the-question-they-leave}{%
\subsection{Open Gaps and the Question They Leave}\label{open-gaps-and-the-question-they-leave}}

Each section has closed with the measurement or computation that its gap requires. Table~\ref{tbl:gaps} collects them.

\begin{longtable}[]{@{}
  >{\raggedright\arraybackslash}p{(\columnwidth - 4\tabcolsep) * \real{0.47}}
  >{\raggedright\arraybackslash}p{(\columnwidth - 4\tabcolsep) * \real{0.06}}
  >{\raggedright\arraybackslash}p{(\columnwidth - 4\tabcolsep) * \real{0.47}}@{}}
\caption{Gaps identified in Sections 2--6 and the measurement or computation that would close each.\label{tbl:gaps}}\tabularnewline
\toprule
What is missing & Section & What would close it \\
\midrule
\endfirsthead
\toprule
What is missing & Section & What would close it \\
\midrule
\endhead
A validated near-surface wind envelope at the scale of a site, for the 2--10 km transition layer and for sub-kilometer obstacles & 2.1 & Entry-descent wind reconstructions repeated across sites and seasons; habitat-scale LES with a common, validated roughness input \\
\rowcolor{tablestripe}Direct turbulent fluxes, and a surface-layer closure that holds for Mars & 2.2 & A fast, multi-axis sensor for eddy covariance; simultaneous fast core-pressure and particle-flux measurements inside an active vortex \\
An exceedance model for extreme winds, at a stated height and averaging time & 2.3, 6.1 & One extreme-value model fitted jointly to the vortex tail, the gust fronts and the synoptic outliers, over a full Martian year at more than two sites, with a shear law validated for Martian roughness \\
\rowcolor{tablestripe}Fluid, impact and thermal-creep thresholds measured together & 2.4 & One low-pressure CO₂ campaign at Mars-representative density and grain size, with all three thresholds measured on the same bed in the same run \\
Force and pressure coefficients of wind-engineering shapes at the Martian Reynolds number & 3.1 & Tests in conventional boundary-layer tunnels in air at \(\mathrm{Re}=10^2\)--\(10^6\), with controlled turbulence intensity and surface roughness \\
\rowcolor{tablestripe}Drag, shedding and damping of thin edges in the transitional regime & 3.2 & Kinetic or DSMC simulation of CO₂ flow past a thin edge at \(\mathrm{M}\lesssim0.1\) and \(\mathrm{Kn}=10^{-2}\)--1, checked against slip-corrected Navier--Stokes, then force measurements in low-density CO₂ \\
A facility that combines Martian density and temperature, boundary-layer inflow and a structure-scale model; a code validated at Martian density & 3.3 & Reynolds-matched tests in conventional tunnels; CO₂ and cold operation of the low-pressure tunnel; a larger Martian-state chamber for the flexible cases; a standardized test procedure for flexible structures \\
\rowcolor{tablestripe}Natural frequencies and gust response of habitat shells; interlayer strength of printed regolith & 4.1 & Shell modal analysis and time-resolved gust loading at habitat-scale \(\mathrm{Re}\); measured interlayer strength \\
Wind response of creased, partially inflated or unpressurized membranes & 4.2 & Deployment and load tests in a CO₂ chamber near 0.6 kPa with imposed flow, recording deformation and modal frequency \\
\rowcolor{tablestripe}Whether lock-in occurs at prototype similarity & 5.1 & An undistorted test with turbulent inflow and added mass and damping measured against speed, with \(\mu^*\) and \(\mathrm{Ca}_f\) varied separately, in air and then at low density \\
Whether deformation feedback weakens at low density, and whether solvers hold at large strain & 5.2 & A time-resolved, synchronized record of flow and deformation under a controlled gust on a flexible membrane at matched \(\mathrm{Ca}_f\) and \(\mu^*\) \\
\rowcolor{tablestripe}A flexible surface structure in Martian-density flow with two-way coupling & 5.3 & A flexible hemisphere or hypar in a low-density CO₂ tunnel at matched \(\mathrm{Ca}_f\) and \(\mu^*\), recording deformation and modal frequency under a controlled gust, to benchmark a partitioned solver whose modulus is measured independently \\
A gust response factor and response factors calibrated for Mars & 6.2 & The Martian inputs of the rows of Sections 2.2, 3.1 and 5.1--5.3 (turbulence and its coherence, force coefficients, damping and coupling factors at Martian density) inserted in the terrestrial formats, which transfer \\
\rowcolor{tablestripe}A reference mission with a design life, and a reliability target for wind & 6.3 & An agreed reference mission first; then reliability-based calibration on a reference structure, combining the extreme-value model, a gust response factor and uncertainty propagation; partial factors last \\
Anchorage against uplift of covered, pressurized shells & 6.3 & Sizing once design pressure and cover thickness are fixed \\
\bottomrule
\end{longtable}

The closures are not independent, and they do not cost the same. Some need no Martian facility at all: the rigid-body coefficients of Section 3.1 need only a conventional tunnel, because the Martian full-scale Reynolds number equals that of a terrestrial model test, and the Perseverance microphone has already produced the first near-continuous wind series at 0.01 s resolution (Section 2.2). The rows of Sections 4.2 and 5.1--5.3 need flexible models, and together with the facility row they converge on one experiment: a flexible structure in low-density CO₂ flow, with deformation and modal frequency recorded under a controlled gust (Sections 3.3, 4.2 and 5.1--5.3). Whether that experiment is needed for every design or once for each family of geometries, and what it must measure, cannot be decided from the literature, because it depends on two questions the literature does not answer: which structures are at risk at all, and which quantity governs their response once the fluid is Martian. For the design load itself the order is fixed by dependency rather than by cost: the reference mission and its design life, then the pressure-governed shell in the terrestrial limit-state format, then the wind chain for exposed and unpressurized elements, and reliability targets and partial factors last (Section 6.3).

That is the question this review leaves open, and the evidence assembled here frames it precisely. A 30 m/s wind at 0.020 kg/m³ exerts about 9 Pa, sixty times less than the same wind on Earth (Section 1.2). But the air that loads a light structure also damps it, since membranes vibrating in air have higher damping than in vacuum (Section 4.2), and it also adds mass to it, about four times the membrane's own mass in one terrestrial case (Section 5.1). Load, damping and added mass all fall with density, and whether a light flexible structure on Mars is therefore safe, or merely different, depends on how they combine. That is a question of similarity rather than of data: it asks how each dimensionless group of the coupled problem moves between planets, which of them carries the Martian difference, and which quantity decides the response once the groups are known. Answering it calls for a dimensional analysis of the coupled, incompressible fluid--structure problem, one that identifies the structures for which the atmosphere rather than the material sets the damping, the failure modes that survive at Martian density, and the terrestrial results and tests that transfer and those that do not. With that answer the closures of Table~\ref{tbl:gaps} could be ordered by dependency, and the flexible-model test toward which Sections 3.3, 4.2 and 5.1--5.3 converge could be given a defined role and specification.

The conclusion of this review can be put in one line: the literature supplies the mechanisms of Martian wind engineering but not, for light flexible structures, its magnitudes, and the structures for which that difference matters most, the membranes and light deployable structures that a sustained presence will require, are those for which the least has been measured.

\bibliographystyle{unsrtnat}
\bibliography{references-review}

\end{document}